\documentclass[sigconf,nonacm]{acmart}
\usepackage{textcase}
\makeatletter
\expandafter\def\expandafter\@secfont\expandafter{\@secfont\MakeTextUppercase}
\makeatother

\usepackage{array}
\usepackage{xurl}
\usepackage{needspace}
\usepackage{subcaption}

\usepackage{enumitem}

\usepackage{tikz}
\newcommand\emphbox[2][fill=black!10]{\tikz[baseline]\node[inner ysep=0pt, 
        inner xsep=2pt, 
        anchor=text, 
        rectangle, 
        rounded corners=1mm,
        #1] {\strut#2};}

\AddToHook{cmd/textbf/before}{\ifvmode\ifinner\else\addvspace{3pt plus 1pt minus 1pt}\fi\noindent\fi}

\hypersetup{hidelinks}

\usepackage{xspace}
\usepackage{pifont}
\newcommand{\system}{MARS\xspace}
\newcommand{\baseline}{Chimera-CPU\xspace} \newcommand{\Kref}{K_{\mathrm{doc}}}
\newcommand{\nprobe}{n_{\mathrm{probe}}}
\newcommand{\Cshortlist}{C_{\mathrm{shortlist}}}
\newcommand{\Clow}{C_{\mathrm{low}}}

\title{MARS: Multi-Vector Retrieval with Fine-Grained Filtering on CPUs and SSDs}
\author{Juelin Liu}
\affiliation{\institution{University of Massachusetts Amherst}
  \city{Amherst}
  \state{Massachusetts}
  \country{USA}
}
\email{juelinliu@umass.edu}

\author{Yanqi Chen}
\affiliation{\institution{University of Massachusetts Amherst}
  \city{Amherst}
  \state{Massachusetts}
  \country{USA}
}
\email{yanqichen@umass.edu}

\author{Qi Qi}
\affiliation{\institution{University of Massachusetts Amherst}
  \city{Amherst}
  \state{Massachusetts}
  \country{USA}
}
\email{qqi@umass.edu}

\author{Alexandra Meliou}
\affiliation{\institution{University of Massachusetts Amherst}
  \city{Amherst}
  \state{Massachusetts}
  \country{USA}
}
\email{ameli@cs.umass.edu}

\author{Marco Serafini}
\affiliation{\institution{University of Massachusetts Amherst}
  \city{Amherst}
  \state{Massachusetts}
  \country{USA}
}
\email{marco@cs.umass.edu}

\begin{document}

\renewcommand{\abstractname}{Abstract}
\begin{abstract}
Multi-vector retrieval, which represents queries and documents as sets of vectors, has become an important primitive for text and multimodal retrieval, with emerging applications in biological sequence analysis.
However, its high computational cost and large index make it expensive to serve.
Existing CPU engines mitigate these costs by filtering candidates before reranking and compressing embeddings, but their computation still limits their throughput and the in-DRAM index becomes costly as corpora grow.
We present \system{}, a CPU engine that can serve its whole index from much cheaper SSD with efficient computation and storage access.
\system{} speeds up merging partial scores and scoring candidates with partitioned document-score reduction and MaxSim scoring on matrix units, and reduces wasted SSD bandwidth with similarity-based placement and uncertainty-guided reranking.
We evaluate \system{} against five state-of-the-art in-memory engines on three ColBERTv2 corpora and against PLAID on two larger ones.
With its whole index on SSD, \system{} achieves up to $7.9\times$ ($4.4\times$ on geometric mean) the throughput of the fastest state-of-the-art engine at Recall@100 $\ge$ 0.95 while using $77$--$174\times$ less DRAM than that engine.
With its whole index in DRAM, it achieves up to $30\times$ ($20\times$), and with only its one-bit codes in DRAM, it retains 81\% of that throughput on geometric mean with 29\% of the memory on average.
On the larger corpora, with up to 7.9 billion token vectors, all-SSD \system{} achieves $12$--$19\times$ the throughput of PLAID while using at most 13.9\,GiB of DRAM.
\end{abstract}
 \maketitle
\pagestyle{plain}

\section{Introduction}
\leavevmode Multi-vector retrievers~\cite{thakur2021beir,weller2026limitations} have emerged as a promising alternative to single-vector retrievers, which encode each document as a single vector and compare documents by the similarity of their vectors~\cite{karpukhin2020dpr,ma2024repllama,wang2024e5mistral}.
A multi-vector model instead represents a document as a set of vectors, one per token, each encoded in the context of the whole document.\footnote{We use text retrieval terminology throughout the paper; for other data, a document can be an image or a protein, and a token one of its patches or residues.}
With \emph{late interaction}, different parts of a document can contribute to its relevance. In ColBERTv2, each query token finds its best match among the document tokens, and MaxSim sums those similarities~\cite{khattab2020colbert,santhanam2022colbertv2}. 
Single-vector embeddings have provable limits on which top-k sets they can represent~\cite{weller2026limitations}, while multi-vector retrievers are more accurate and generalize better out of domain~\cite{thakur2021beir,santhanam2022colbertv2,handa2026flint}.
Multi-vector retrieval is now supported in production search engines and vector databases~\cite{elastic2025rankvectors, qdrant2024multivector, weaviate2025multivector}, and is spreading beyond text to
visual document retrieval~\cite{faysse2025colpali}, video retrieval~\cite{reddy2025videocolbert,kordopatis2019visil}, recommendation~\cite{mind}, and protein homolog search~\cite{cohn2026protocol}.

Compared to traditional single-vector retrieval, multi-vector retrieval introduces two systems challenges: its index is larger, because it needs to store vectors per token instead of per document, and computation is more expensive, because each query and document has multiple vectors to consider.
Addressing these challenges while keeping high retrieval accuracy has been the topic of several recent multi-vector retrieval systems~\cite{santhanam2022plaid,nardini2024emvb,dhulipala2024muvera,scheerer2025warp,bian2025igp,jaasaari2026lemur,tian2026gem,chen2026chimera}. 

\textbf{Fine-grained filtering and its limitations.}
Computing MaxSim for every document is expensive, so retrieval engines first \emph{filter} the corpus with approximate scores and then \emph{rerank} the shortlist using MaxSim~\cite{santhanam2022plaid,nardini2024emvb,dhulipala2024muvera,jaasaari2026lemur,chen2026chimera}. What the engine scores during filtering determines how much work remains for reranking. Some engines filter with one vector per document~\cite{dhulipala2024muvera,jaasaari2026lemur}, whereas \emph{fine-grained filtering} scores the compressed vectors of individual tokens~\cite{chen2026chimera}; this closer approximation to MaxSim yields a shorter shortlist at the same recall.
However, existing approaches face two major challenges when targeting cost-efficient, large-scale retrieval.

\begin{figure}[t]
\centering
\includegraphics[width=\columnwidth]{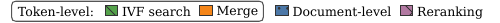}\\[1pt]
\begin{subfigure}[t]{0.655\columnwidth}
\centering
\includegraphics[width=\linewidth]{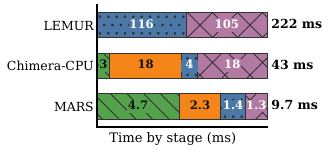}
\caption{Latency by stage}
\label{fig:cpu-progression}
\end{subfigure}\hfill
\begin{subfigure}[t]{0.325\columnwidth}
\centering
\includegraphics[width=\linewidth]{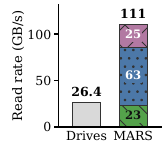}
\caption{SSD bandwidth}
\label{fig:motivation}
\label{fig:demand}
\label{tab:demand}
\end{subfigure}
\caption{Mean query latency and SSD bandwidth on MS~MARCO, Recall@100 $\ge$ 0.95. (a)~Index in DRAM, with 48 concurrent queries, one per core. (b)~SSD read rate needed at \system{}'s in-DRAM throughput on 96 threads.}
\Description{(a) Three horizontal bars for MS MARCO, each split into its engine's stages in execution order and drawn to its own length, with the stage times in milliseconds and the total at the right.
LEMUR, 222 ms: document-level filtering by graph search 116 and reranking 105.
\baseline (a CPU version of Chimera's pipeline with AVX-512 scoring and dense document-score arrays), 43 ms: IVF search 3.3, merge 18, document-level filtering 4, and reranking 18.
MARS, 9.7 ms: IVF search 4.7, merge 2.3, document-level filtering 1.4, and reranking 1.3.
Totals include query preparation (and LEMUR's query encoding), which take under 1\% and are not drawn. (b) Two vertical columns for MS MARCO, read rate in GB/s: the drives' maximum read bandwidth, 26.4 GB/s, and the read bandwidth MARS would need with all tiers on SSD at its all-DRAM throughput, 111 GB/s (23, 63, and 25 GB/s), with the reads of the scan (the IVF tier), refinement (the flat tier), and reranking (the residuals) stacked from the bottom.
One legend above both panels names IVF search (green, hatched) and merge (orange) inside a frame labeled token-level, then document-level filtering (blue, dotted) and reranking (purple, cross-hatched).}
\label{fig:intro}
\end{figure}

First, fine-grained filtering adds a cost of its own: merging the partial scores of token-level filtering into document scores.
Chimera~\cite{chen2026chimera} is a recent system that achieves highly selective filtering using RaBitQ compression, but relies on GPU acceleration for filtering.
In our CPU implementation of Chimera's pipeline (\baseline), this merge takes 42\% of the query time on MS~MARCO
(Figure~\ref{fig:cpu-progression}); thus, achieving similarly effective filtering at high throughput on commodity CPUs remains a challenge.

Second, existing engines maintain memory-resident indexes with storage requirements proportional to the size of the dataset~\cite{santhanam2022plaid,nardini2024emvb,dhulipala2024muvera,scheerer2025warp,bian2025igp,jaasaari2026lemur,tian2026gem,chen2026chimera}.
Table~\ref{tab:positioning} summarizes how existing engines filter, which processor architecture they are designed for, and which parts of their index they keep on SSD. As the dataset grows, these systems must either provision additional memory or use more aggressive compression.
The former increases hardware costs, while the latter is likely to reduce filtering accuracy, so a larger shortlist must be reranked to maintain a given recall target.
Even with one-bit RaBitQ codes, the filtering index of a million-scale dataset such as MS MARCO, which consists of 8.8 million documents, takes 24.8\,GiB; storing every token at eight bits per coordinate takes 71\,GiB (Table~\ref{tab:storage}).
This cost grows linearly with the size of the corpus, which can in many cases reach hundreds of millions of documents~\cite{bajaj2016msmarco, qdrant2026pubmedmv}.
Supporting efficient fine-grained filtering with an SSD-resident index remains an open challenge.

Documents filtered into the shortlist need to be reranked. When their token embeddings reside on SSD, the engine must fetch them to compute the final scores. Efficient SSD serving thus requires less I/O in both filtering and reranking without losing recall.

\textbf{\system: Fast fine-grained filtering on CPUs and SSDs.}
In this paper, we propose MARS, a system that exploits the benefits of fine-grained filtering without incurring prohibitive computation and memory costs, enabling high-throughput multi-vector retrieval on commodity CPU–SSD servers.

\suppressfloats[t] \begin{table}[t]
\centering
\small
\setlength{\tabcolsep}{1pt}
\begin{tabular*}{\columnwidth}{@{\extracolsep{\fill}}>{\raggedright\arraybackslash}m{0.27\columnwidth} c c@{\hspace{6pt}}c@{\hspace{7pt}}c@{}}  \toprule
System & Scores & Processor & SSD filter & SSD rerank \\
\midrule
PLAID~\cite{santhanam2022plaid} & centroids & CPU or GPU & \ding{55} & \ding{55} \\
\midrule
EMVB~\cite{nardini2024emvb}, IGP~\cite{bian2025igp}, GEM~\cite{tian2026gem} & centroids & CPU & \ding{55} & \ding{55} \\
\midrule
MUVERA~\cite{dhulipala2024muvera}, LEMUR~\cite{jaasaari2026lemur} & single vector & CPU & \ding{55} & \ding{55} \\
\midrule
WARP~\cite{scheerer2025warp} & residual codes$^{*}$ & CPU & \ding{55} & \ding{55} \\
\midrule
ESPN~\cite{shrestha2023espn} & single vector & CPU+GPU & \ding{55} & \ding{51} \\
\midrule
STELLAR~\cite{guo2026stellar} & sparse vector & CPU & \ding{55} & \ding{51} \\
\midrule
Chimera~\cite{chen2026chimera} & RaBitQ codes & CPU+GPU & \ding{55} & \ding{55} \\
\midrule
\textbf{\system{}} & RaBitQ codes & CPU & \ding{51} & \ding{51} \\
\bottomrule
\end{tabular*}
\caption{Filtering and hardware in multi-vector retrieval engines. $^{*}$WARP scores only tokens in the probed lists.} \label{tab:positioning}
\end{table}

\system is based on the insight that \emph{a major bottleneck for fine-grained filtering on CPU-SSD servers is the data movement cost}: the matrix units of modern CPUs speed up scoring, but not the movement of scores between cache and memory.
Even with the whole index in DRAM, merging token scores into document scores is limited by memory accesses, because the merge state far exceeds the CPU caches: existing pipelines either update a corpus-sized array of document scores in place~\cite{chen2026chimera}, which causes many small, sparse writes, or merge document-sorted lists, which rereads and rewrites the partial scores at every merge~\cite{scheerer2025warp}.
\system instead appends token scores sequentially to buffers partitioned by document ID range, so that each range's aggregation state fits in a core's private cache, as in cache-conscious database aggregation~\cite{boncz1999radix,polychroniou2014partitioning,muller2015aggregation}.
Unlike a traditional group-by, MaxSim aggregates at two levels, a maximum per query token and then a sum per document; \system computes both in one pass by ordering each range's scores by query token.
To score tokens, \system uses Intel's AMX matrix units and unpacks each compressed document token only once for all query tokens.

Figure~\ref{fig:intro} previews key results and motivates our design choices.
On MS~MARCO, \baseline spends 18\,ms per query merging token matches and another 18\,ms reranking, compared with 105\,ms of reranking in LEMUR. With faster reduction and scoring, \system takes only 9.7\,ms per query (Figure~\ref{fig:cpu-progression}). Sustaining its in-memory throughput with all three index tiers on SSD would require 111\,GB/s, over four times the 26.4\,GB/s our six drives deliver with large reads (Figure~\ref{fig:motivation}). 
This gap raises two storage questions: which reads can \system combine, and which can it avoid?
During filtering, fetching one candidate brings an entire SSD page into memory. 
Moving a fine-grained filtering index to SSD reduces the need for aggressive compression but introduces a large number of small, scattered reads.
During reranking, reading every shortlisted document at full precision can fetch more bits than the engine needs to determine the top results.

Our insight here is that even though multi-vector retrieval performs separate filtering index lookups for each query token, the accessed candidate documents tend to be similar.
\system exploits this locality through a
placement that needs no query workload: it measures the similarity of two documents with symmetric Chamfer similarity, a variant of MaxSim, walks a nearest-neighbor graph of the documents to order them, and, thus, places documents that one query is likely to fetch on the same or adjacent SSD pages.
During filtering, \system also scores every document on each fetched page, improving recall without additional I/O.

After filtering, reading document token embeddings from SSD during reranking is also expensive.
\system{} reduces this cost through uncertainty-guided reranking.
Fine-grained filtering essentially produces an estimate of the MaxSim score between query tokens and candidate documents.
Our key insight is that these MaxSim score estimation errors are not independent: query tokens that share the same best-matching document token can have correlated errors, whose covariance must be accounted for when aggregating scores for the entire query.
\system{} introduces a new reranking algorithm that accounts for these correlations when estimating score uncertainty and exploits these estimates at two granularities.
First, it reranks only candidates whose score uncertainty could affect the top~$k$ results.
Second, it progressively refines individual embeddings, fetching the four least significant bits of their residuals only when the four most significant bits are not accurate enough.

We evaluate \system on three ColBERTv2 corpora against five state-of-the-art {\em fully in-memory} CPU engines.
Even with \emph{every tier on SSD}, \system{} achieves $4.4\times$ the throughput of the fastest engine on geometric mean at Recall@100 $\ge$ 0.95, with only 1.2--1.9\,GiB of DRAM, $77$--$174\times$ less than that engine uses.
With its {\em whole index in memory}, it achieves $20\times$, and with only its filtering index in DRAM, it retains 81\% of that throughput with 29\% of the memory.
\system thus lets a deployment trade memory for throughput while staying faster than existing engines.
On two larger corpora, Wikipedia (21\,M documents) and MS MARCO v2 (138\,M documents, 7.9\,B tokens), all-SSD \system serves $12\times$ and $19\times$ the throughput of PLAID, while using only 4.1 and 13.9\,GiB of DRAM, respectively. PLAID keeps its Wikipedia index in 324\,GiB of DRAM and memory-maps its MS MARCO v2 index from the same drives.

\textbf{Contributions and outline.}
\emphbox{Section~\ref{sec:problem}} reviews multi-vector retrieval and RaBitQ compression and identifies where fine-grained filtering spends its time and I/O; \emphbox{Section~\ref{sec:architecture}} presents \system's three-tier index and search pipeline. We then make four contributions that let \system serve each index tier efficiently from DRAM or SSD:
\begin{itemize}[leftmargin=10pt]
    \item \emph{Partitioned document-score reduction:} combining token scores within cache-sized document ranges. \emphbox{Section~\ref{sec:reduce}}
    \item \emph{MaxSim scoring on matrix units:} an AMX kernel that unpacks each document token's code once for every query token. With partitioned reduction, it cuts \baseline's in-DRAM mean query latency by $4.5$--$5.5\times$ at the same settings. \emphbox{Section~\ref{sec:amx}}
    \item  \emph{Similarity-based placement:} an SSD layout that makes one query's reads more likely to share pages, cutting SSD requests by 23--39\% with identical results, plus page-mates that raise recall without extra reads. \emphbox{Section~\ref{sec:storage}}
    \item  \emph{Uncertainty-guided reranking:} an error model for MaxSim scores that accounts for query tokens sharing a best match, used to decide which candidates to rerank and which low-order bits to read. It reads 40--54\% less residual data at Recall@100 $\geq 0.99$, raising throughput $1.8$--$2.2\times$ on a single SSD. \emphbox{Section~\ref{sec:uncertainty}}
\end{itemize}
\emphbox{Section~\ref{sec:eval}}
compares \system with in-memory engines, isolates each technique's contribution, tests whether the shared-winner error model is calibrated, and evaluates deployment: transfer to unseen queries, scaling with drives and load, and corpora of up to 138\,M documents.
\emphbox{Section~\ref{sec:related}} reviews related work, and \emphbox{Section~\ref{sec:conclusion}} summarizes our findings and discusses limitations and future work.

 \section{Background and Motivation}
\label{sec:problem}

This section provides a brief review of multi-vector retrieval (Section~\ref{sec:formulation}), the RaBitQ token compression that \system builds on (Section~\ref{sec:rabitq}), and two-stage retrieval (Section~\ref{sec:positioning}), then identifies the costs of fine-grained filtering on CPUs and SSDs (Section~\ref{sec:challenges-opportunities}). 

\subsection{Multi-Vector Retrieval}
\label{sec:formulation}
ColBERTv2~\cite{santhanam2022colbertv2}, the encoder used in our experiments, represents a query $Q$ and a document $D$ as sequences of $n_Q$ and $n_D$ contextual token vectors, respectively.
It encodes documents offline.
ColBERTv2 scores documents using MaxSim~\cite{khattab2020colbert}.
Each query token contributes its highest inner product with any document token, and the document score is the sum of these contributions (Equation~\ref{eq:maxsim}).
This late interaction allows different query tokens to draw evidence from different parts of the same document.
\begin{equation}
S(Q,D)=\sum_{i=1}^{n_Q}\max_{1\leq j\leq n_D}\langle q_i,d_j\rangle.
\label{eq:maxsim}
\end{equation}

Direct MaxSim scoring computes an $n_Q \times n_D$ matrix of inner products and sums its row maxima.
An exhaustive search repeats it for every document, although only the top~$k$ are returned.

\begin{table}[!t]
\centering
\small
\setlength{\tabcolsep}{3pt}
\begin{tabular*}{\columnwidth}{@{\extracolsep{\fill}}l r r r@{}}
\toprule
Embedding representation & LoTTE & HotpotQA & MS MARCO \\
\midrule
One FP32 vector per document & 1.2\,GiB & 2.5\,GiB & 4.2\,GiB \\
One 8-bit vector per token & 31.7\,GiB & 33.7\,GiB & 71.1\,GiB \\
\bottomrule
\end{tabular*}
\caption{Storage for 128-dimensional document embeddings.
}
\label{tab:storage}
\label{fig:storage}
\end{table}
\subsection{Token Compression with RaBitQ}
\label{sec:rabitq}

A multi-vector index stores one vector per token rather than per document, so it is far larger than a single-vector index. To reduce index size, engines compress the vectors.
RaBitQ~\cite{gao2024rabitq, gao2024extendedrabitq} applies a random orthogonal rotation to each token embedding and quantizes each rotated coordinate to a few bits. 
The leading bit of each quantized coordinate records its sign; together, the sign bits for all coordinates form the token's \textbf{one-bit code}, from which inner products with a query can be estimated cheaply, with a known error bound. The remaining bits form the \textbf{residual}, which restores near full precision.
\system uses nine bits per coordinate and splits each residual coordinate into its four most significant bits (the \textbf{high bits}) and four least significant bits (the \textbf{low bits}), stored in separate high and low planes so that the low bits are read only for the documents whose scores need them (Section~\ref{sec:progressive}). 

\subsection{Two-Stage Retrieval}
\label{sec:positioning}
To avoid scoring every document with MaxSim, multi-vector retrieval engines typically run in two stages~\cite{santhanam2022plaid,nardini2024emvb,dhulipala2024muvera,bian2025igp,tian2026gem,jaasaari2026lemur,chen2026chimera}.
\emph{Filtering} selects a shortlist of candidate documents using approximate scores computed from compact representations.
\emph{Reranking} then scores each candidate with MaxSim and returns the top~$k$.

How much work filtering saves depends on what it scores.
Consider two state-of-the-art engines: LEMUR~\cite{jaasaari2026lemur}, a CPU engine that filters with one learned vector per document, and Chimera~\cite{chen2026chimera}, a GPU-CPU co-processing engine that performs \emph{fine-grained filtering}, scoring individual token codes to approximate MaxSim (Table~\ref{tab:positioning}). 
LEMUR searches an HNSW graph of its document vectors and sends the resulting candidates directly to reranking.
For each query token, Chimera scores the one-bit RaBitQ codes in nearby inverted lists to identify candidate documents.
It then estimates MaxSim for each candidate using the one-bit codes of all its tokens, including those outside the probed lists, and shortlists the highest-scoring documents for reranking.
Both engines then rerank the surviving documents, using the original FP32 token vectors in LEMUR and the one-bit codes plus full residuals in Chimera.

Throughout the paper, we compare against \baseline, our port of Chimera's GPU-based pipeline to the CPU.
It runs Chimera's filtering on the CPU with RaBitQ-Library's AVX-512 kernels~\cite{rabitq_library} and score arrays indexed by document ID, then reranks a fixed-length shortlist with full residuals.
With both indexes in DRAM, reranking takes 105\,ms per query in LEMUR and 18\,ms in \baseline on MS~MARCO at Recall@100 $\geq 0.95$ (Figure~\ref{fig:cpu-progression}).

\subsection{Challenges and Opportunities}
\label{sec:challenges-opportunities}
Fine-grained filtering saves reranking time but adds a merge step to combine token matches into document scores. On MS~MARCO, the merge takes 18 of \baseline's 43\,ms per query. Together, merging and reranking account for most of that time (Figure~\ref{fig:cpu-progression}).

\textbf{Compute cost on CPUs.} 
\baseline spends most of its query time in two places. First, a query token can match the same document in several inverted lists. Like the GPU implementation of Chimera~\cite{chen2026chimera}, \baseline keeps each query token's best match per document, and the sums of those maxima, in arrays indexed by document ID. Successive matches can be far apart in document ID, so updates scatter across corpus-sized arrays and miss in cache. Second, during document-level filtering and reranking, RaBitQ-Library's AVX-512 kernels~\cite{rabitq_library} score a document's compressed tokens against one query token at a time, unpacking the same codes once per query token.  Section~\ref{sec:cpu} tackles both computation costs, making fine-grained filtering fast on commodity CPUs.

\textbf{Serving the index from SSD.}
With the entire index on SSD, \baseline reads 18.5\,MB per MS~MARCO query, and filtering accounts for 75\% of those bytes. The candidate records that filtering reads are scattered across SSD pages: an MS~MARCO record averages 1.0\,KiB, but fetching it in isolation requires a 4\,KiB page read. Since documents fetched by the same query tend to be similar, placing similar records together could let one page read serve several candidates (Section~\ref{sec:storage}).

Reranking offers a different opportunity to save reads. A candidate whose one-bit score falls well below the top-$k$ cutoff may not need its residual at all, and for many of the remaining candidates the high bits alone may settle whether they enter the top $k$.
Both decisions depend on how much the approximate score could change. Section~\ref{sec:uncertainty} estimates that uncertainty by accounting for a shared source of error: when two query tokens match the same document token, both scores depend on the same quantized vector.

\begin{figure}[t]
\centering
\definecolor{figtwopill}{HTML}{C8C8C8}
\begin{tikzpicture}[pill/.style={fill=figtwopill, text=black, rounded corners=0.0171\columnwidth, inner xsep=0.0085\columnwidth,
    inner ysep=0pt, minimum height=0.0343\columnwidth, minimum width=0.0808\columnwidth,
    font=\fontsize{6.3}{6.3}\selectfont}]
\node[inner sep=0, anchor=south west] (fig) at (0,0) {\includegraphics[width=\columnwidth]{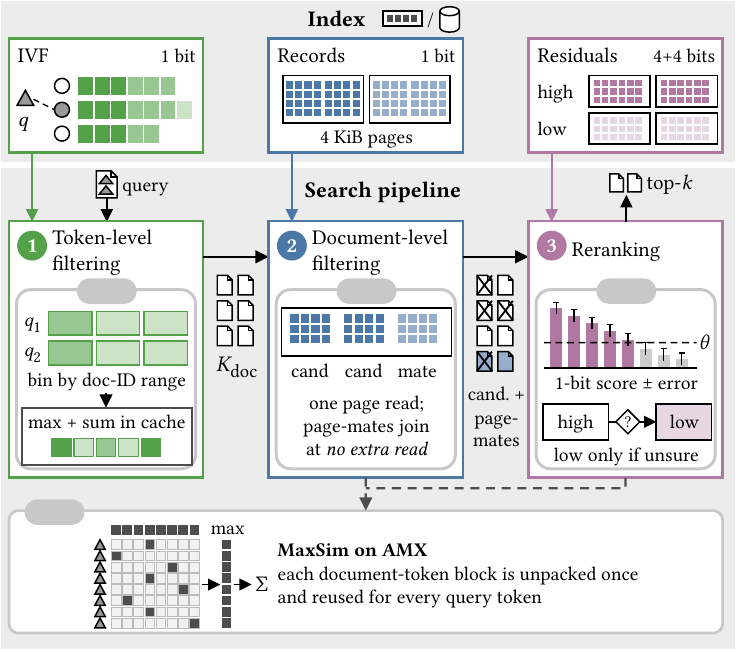}};
\begin{scope}[x={(fig.south east)}, y={(fig.north west)}]
\node[pill] at (0.1444, 0.5535) {Section~\ref{sec:reduce}};
\node[pill] at (0.4957, 0.5535) {Section~\ref{sec:storage}};
\node[pill] at (0.8470, 0.5535) {Section~\ref{sec:uncertainty}};
\node[pill, anchor=west] at (0.0333, 0.2145) {Section~\ref{sec:amx}};
\end{scope}
\end{tikzpicture}
\caption{MARS index tiers and search stages. }
\Description{Right, in a grey box labeled Search pipeline, the three steps a query passes through, top to bottom, from the query at the box's top right to the top-k results at its bottom right; the query is drawn as a document icon holding two shaded triangles, its tokens: 1 token-level filtering, which passes K-doc candidate documents; 2 document-level filtering, where the candidates and blue page-mates enter and half are crossed out, leaving a shortlist of four; and 3 reranking, which reads the high four bits for all four shortlisted documents and the low four bits for one of them, then returns the top-k.
Left, beside its step and joined to it by a dashed arrow, the tier each step reads, outlined in the step's color: green for token-level filtering and the IVF, blue for document-level filtering and the records, purple for reranking and the residuals.
A grey box labeled Index encloses the three tiers and shares its top and bottom edges with the Search pipeline box; a memory module, a slash, and a drive on its title line mark that each tier resides in DRAM or on SSD.
The IVF tier shows six leaf centroids in two columns of three, each followed by its leaf of one-bit token codes from several documents in shades of green, the centroids of the two probed leaves grey, each joined by a dashed line to the shaded triangle of the query token that probes it, labeled q-1 and q-2; records, one per document, with similar documents' records sharing a page; and three residuals, each a box holding one document's dark purple high plane beside its light purple low plane, each plane four tokens by four dimensions, the shape of a record.}
\label{fig:overview}
\end{figure}
 
\begin{figure*}[t]
\centering
\includegraphics[width=\textwidth]{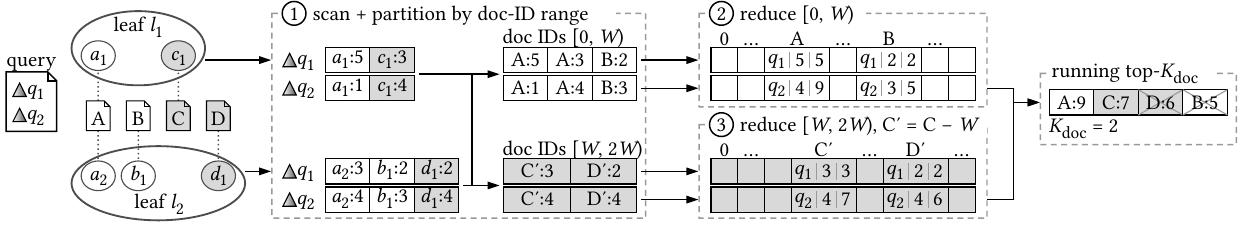}
\caption{An example of partitioned reduction. Steps 2 and 3 make scattered updates to a cache-optimized state array indexed by document offset; each slot holds a query token's ID, its maximum, and the sum. The final sums flow into a running top-$\Kref$.}
\Description{Two bands, the top for document range [0, W) and the bottom for [W, 2W), each with one row per query token, q1 above q2.
On the left: leaf l1, a circle labeled leaf l1 inside at its top, around tokens a1 and c1, level with the top band, and leaf l2, a circle labeled leaf l2 inside at its bottom, around a2, b1, and d1, level with the bottom band; between them, documents A, B, C, and D as small page icons in that order, each joined by a vertical dotted line to its tokens above or below (A to a1 and a2); further left, the query, a page icon labeled query and holding q1 and q2.
Tokens and tiles of A and B are white and of C and D grey.
An arrow from each leaf leads into box 1, scan + partition by doc-ID range: the leaf's partial scores as token:score tiles (l1: q1 a1:5, c1:3; q2 a1:1, c1:4; l2: q1 a2:3, b1:2, d1:2; q2 a2:4, b1:3, d1:4), joined through one connector to each range's bins as document:score tiles ([0, W): q1 A:5, A:3, B:2; q2 A:1, A:4, B:3; [W, 2W): q1 C':3, D':2; q2 C':4, D':4).
Each range's bins lead, one arrow per query token, into its box, which shows the range's state array after the q1 bin (top row) and after the q2 bin (bottom row). An index row above each array numbers seven slots, 0, ..., A, ..., B, ..., and an empty slot in [0, W), and 0, ..., an empty slot, C', ..., D', ... in [W, 2W), one empty slot between each range's two documents and no two documents in the same column; each document's slot holds token | max | sum: 2, reduce [0, W), slot A q1 | 5 | 5 then q2 | 4 | 9, slot B q1 | 2 | 2 then q2 | 3 | 5; 3, reduce [W, 2W), slot C q1 | 3 | 3 then q2 | 4 | 7, slot D q1 | 2 | 2 then q2 | 4 | 6.
Box 3's name also reads C' = C - W. Both q2 rows join and lead into an unnumbered box at the right, midway between the bands, running top-K-doc: A:9, C:7, with D:6 and B:5 crossed out, and under them K-doc = 2.}
\label{fig:aggregation}
\end{figure*}

\section{\system Architecture}
\label{sec:architecture}

\textbf{Three-stage retrieval.}
Figure~\ref{fig:overview} shows MARS's index and search pipeline.
Each query passes through three stages. Each stage reads a different index tier and prunes the candidate documents using increasingly complete and precise RaBitQ codes (Section~\ref{sec:rabitq}).
{\em Token-level filtering} scans inverted lists of one-bit token codes to identify candidate documents.
{\em Document-level filtering} scores each candidate over the one-bit codes of all its tokens to form a shortlist.
{\em Reranking} scores the shortlisted documents using their residuals, reading only the high bits when they suffice.

Once \system receives the query tokens from an upstream encoder, token-level filtering performs an IVF search for each query token's nearest document tokens.
The search starts by routing each query token to $\nprobe$ nearby IVF leaves (inverted lists). Routing first finds the nearest coarse centroids and then the nearest leaf centroids within those coarse clusters. 
Then, it finds each query token's best match per document across leaves and sums those maxima. The $\Kref$ highest-scoring documents advance.
On the CPU, \system speeds up this step by partitioning partial scores by document-ID range so that their aggregation stays in cache (Section~\ref{sec:reduce}).

The next step is document-level filtering.
Each candidate's record holds the one-bit codes for all its tokens, including those outside the probed leaves.
MARS unpacks each block of codes once and uses AMX to score it against multiple query tokens (Section~\ref{sec:amx}). On SSD, MARS places similar documents' records together so one page read can serve several candidates. It also scores other documents whose records fit on a fetched page, letting these \emph{page-mates} compete for the shortlist without another read (Section~\ref{sec:storage}).

The final step is reranking.
Before reading residuals, MARS uses uncertainty in the one-bit scores to choose a shortlist for each query (Section~\ref{sec:adaptive}). 
It then uses AMX to score each shortlisted document at higher precision (Section~\ref{sec:amx}). Progressive reranking reads the high four residual bits first and uses the resulting scores to decide which documents need the low bits to resolve top-$k$ membership or the order of the leading ten results (Section~\ref{sec:progressive}).

\textbf{Three index tiers.} 
\system builds one index tier for each stage. 
In the first tier, {\em IVF leaves} (inverted lists) group tokens by centroid for token-level filtering, which needs nearby tokens grouped across documents.
In the second tier, {\em document records} group tokens by document for document-level filtering.
The third tier holds the higher-precision {\em residuals} read during reranking, where tokens are grouped by document and by residual plane.

Each tier can reside in DRAM or on SSD, so its placement determines how much memory \system needs and which stages issue SSD reads.
Keeping all three tiers in DRAM avoids SSD reads during search. Placing all three on SSD saves DRAM but requires reads during both filtering and reranking. Because the residual tier alone accounts for about three quarters of the index (Section~\ref{sec:eval-construction}), the \emph{hybrid} placement keeps both filtering tiers in DRAM and fetches only shortlisted documents' residuals from SSD. In all three placements (\emph{all-DRAM}, \emph{all-SSD}, and \emph{hybrid}), the centroid router, document metadata, and execution buffers stay in DRAM (Section~\ref{sec:eval-setup}).

 \section{Efficient CPU Execution}
\label{sec:cpu}
This section presents \system's two techniques for speeding up CPU execution. 
Partitioned document-score reduction (Section~\ref{sec:reduce}) speeds up the merge in token-level filtering.
MaxSim scoring on matrix units (Section~\ref{sec:amx}) speeds up candidate scoring in document-level filtering and reranking. 
Together, the merge and scoring steps take most of a query's CPU time in \baseline (Figure~\ref{fig:cpu-progression}).

\subsection{Partitioned Document-Score Reduction}
\label{sec:reduce}

Token-level filtering combines each query token's matches from several IVF leaves into one score per document. This score approximates each document's MaxSim score (Equation~\ref{eq:maxsim}) because filtering visits only the probed leaves. 
Let $\mathcal L_i$ be the leaves probed by query token $i$. Within each such leaf $l$, $a_{l,i,D}$ is the highest score that $i$ assigns to a token of document $D$, or zero if the leaf contains no token from $D$ or only negative ones: the scan keeps only positive scores, so such a token counts as missing (filled below).
The resulting document score is
\begin{equation}
 \widehat S_{\mathrm{tok}}(Q,D)=\sum_{i=1}^{n_Q}\max_{l\in\mathcal L_i} a_{l,i,D}
 \label{eq:discovery}
\end{equation}

Every engine with token-level filtering computes this score; they differ in how they merge each document's matches. We first describe two existing approaches, then \system's partitioned reduction, which Figure~\ref{fig:aggregation} traces through its three steps.

\textbf{Existing approaches.}
\baseline follows Chimera~\cite{chen2026chimera}: it keeps each query token's best match per document in an array indexed by document ID, together with the sum of these maxima. A query token's matches arrive leaf by leaf, not in document order, so consecutive updates touch distant entries. On MS~MARCO, the sums alone take about 35\,MB, far more than a core's L2 cache, causing excessive L2 cache and LLC misses during the merge (Section~\ref{sec:eval-compute}).

WARP~\cite{scheerer2025warp} instead builds on the idea that once the tokens inside each leaf are sorted by document ID, the matches from each leaf are already sorted by document ID as well. For each query token, it keeps each probed leaf's matches as pairs of document ID and score. It first merges a query token's lists, keeping each document's maximum, and then merges the per-token lists by summing. Since the matches are already sorted by document ID, it can use a sorted merge for both steps. This avoids scattered memory accesses but reads and writes the partial scores again at every merge. 

\textbf{Cache-optimized document-score reduction.}
\system keeps Chimera's scattered accesses in cache by splitting the per-document state into partitions that fit the private CPU cache of each core (e.g., L2). Each partition corresponds to a different document-ID range. Three implementation optimizations further improve performance: \system partitions matches during the scan, fuses the maximum and the sum into one update, and vectorizes the updates with AVX-512. 

First, as it scans the IVF leaves (step~1), \system appends each match to a bin for its document-ID range and query token, so no later pass regroups them; the range width $W$ (default $2^{16}$) is set per machine so one range's state fits in a core's private cache.

Second, \system reduces one range at a time (steps~2 and~3), reading the range's bins sequentially in query-token order.
Each document's slot holds the current query token, that token's maximum, and the document's running sum.
When a later match raises the maximum, \system adds only the increase to the sum, so one pass computes both reductions without writing an intermediate list of maxima.
In step~2, $A$'s first match in the $q_1$ bin, 5, sets its slot to $(q_1, 5, 5)$. The second match, 3, does not update the slot because it is smaller than 5, the running maximum of $q_1$ for $A$.
In the $q_2$ bin, the first match, 1, changes the token, so \system starts a new maximum of 1 and raises the sum to 6.
The next match, 4, raises the maximum by 3, so \system adds 3 and the slot ends at $(q_2, 4, 9)$.
After each range, \system merges the range's best documents into the running top~$\Kref$.

Third, \system vectorizes the updates with AVX-512 intrinsics.
Each entry in the partitioned bins packs the document's offset within its range and its quantized score together, so one vector register holds many entries.
Each slot likewise packs the token stamp, the maximum, and the running sum together, so \system fetches the slots of a register's entries with vector gathers, applies the update rule to all of them in registers, and writes them back with vector scatters.
\system thus reads the partitioned bins sequentially and keeps all of the scattered updates within the cache.

\textbf{Filling missing tokens.}
A query token's best match in a document may lie in an unprobed leaf.
Following XTR~\cite{lee2023xtr} and WARP~\cite{scheerer2025warp}, \system fills missing scores empirically using a per-token estimate: $\phi_i$ is half the mean partial score observed for query token $i$ during the scan. 
Because $\phi_i$ is the same for every document, subtracting it once from each observed maximum yields the same ranking as adding it for each missing match and requires no extra pass.
Compared with assigning zero to missing matches, this correction reaches the same recall target with fewer candidates (Table~\ref{tab:retuned}).

\subsection{MaxSim Scoring on Matrix Units}
\label{sec:amx}
\textbf{Reusing document blocks.}
During document-level filtering and reranking, every query token is scored against the same candidate's tokens.
\baseline processes the candidate's compressed codes one query token at a time using RaBitQ-Library's AVX-512 kernels~\cite{andre2015fastscan,rabitq_library}.
\system uses AVX-512 to prepare 16 document tokens as byte operands and reuses that block across query tokens.
Intel AMX operates on tile registers, each of which holds a small matrix~\cite{villarreal2024amx}.
One AMX dot-product instruction compares 16 query tokens with 16 document tokens over 64 embedding coordinates, accumulating a $16\times16$ tile of 32-bit partial scores.
For ColBERTv2's 128-dimensional embeddings, the kernel accumulates two 64-coordinate chunks.
If the query has more than 16 tokens, the next group reuses the prepared document block.
During high-plane reranking, \system packs each sign bit and its four high residual bits into one byte so that the same matrix product accounts for both.

\textbf{Keeping only the maxima.}
MaxSim needs only the best document-token match for each query token.
After scoring a document block, \system updates each query token's running maximum and discards the block's pairwise scores.
Once it has processed all blocks, it sums the maxima to obtain the document score.
In document-level filtering, the kernel keeps only these maxima; during high-plane reranking, it also records which document token produced each maximum, the query token's winner, which the error model needs (Section~\ref{sec:progressive}).
This avoids writing and rereading the full query-by-document score matrix.
Fused GPU MaxSim kernels use a similar reduction with floats~\cite{pony2026flashmaxsim,sharma2026tilemaxsim}.

\textbf{Running without AMX.}
On CPUs without AMX, MARS runs the same block reuse on its AVX-512 VNNI kernels, which compute the same scores (Figure~\ref{fig:kernels}).
\section{Similarity-Based Placement on SSD}
\label{sec:storage}
When document records are stored in document-ID order, the records accessed during document-level filtering seldom share a page: on the LoTTE dataset~\cite{santhanam2022colbertv2}, 93\% of candidates need a separate read.
Offline, \system places records likely to be fetched together on the same 4\,KiB page, so one read can supply several candidates.

\textbf{Placing records.} On LoTTE, two candidates from the same query are more similar under one-bit Chamfer similarity than a randomly sampled document pair in 82\% of 10{,}000 sampled comparisons, so \system places similar records together.
It builds a nearest-neighbor graph over the documents with NN-descent~\cite{dong2011nndescent}, scoring each pair with symmetric Chamfer similarity~\cite{kordopatis2019visil}: $c(A,B)=\tfrac12\bigl(S(A,B)/|A|+S(B,A)/|B|\bigr)$ averages the length-normalized MaxSim scores $S$ of two documents $A$ and $B$ in both directions.
A greedy depth-first walk turns the graph into a file order: from the last placed document, it visits the most similar unplaced neighbor, backtracking when none remains.
A LoTTE record averages 1.8\,KiB, so a page holds several records; with this order, the share of candidates that need a separate read falls from 93\% to 65\%.
Residuals follow the same document order, because reranking reads a subset of these candidates.
\system orders the IVF leaves the same way, placing leaves with similar centroids consecutively within each coarse cluster so that one request can fetch several leaves a query token probes.

\textbf{Page-mates.}
A page fetched for one candidate can also contain a similar document that filtering missed. As in Starling's block search~\cite{wang2024starling}, MARS scores documents whose records are wholly within the fetched pages and lets these \emph{page-mates} compete for the shortlist. This costs additional scoring but requires no additional reads. The resulting recall gain lets MARS reach the same target with a smaller $\Kref$ (Table~\ref{tab:retuned}). MARS scores only the candidates when records reside in DRAM.

\textbf{Comparison with prior work.}
Prior work clusters objects by observed access patterns~\cite{tsangaris1991clustering}, which requires a query trace; reassigns document identifiers to compress posting lists~\cite{shieh2003docid,dhulipala2016bisection}, which optimizes their size rather than co-access; or packs the neighbors of a single-vector search graph into disk blocks~\cite{wang2024starling}. \system instead predicts co-access from the index itself, before serving any query: candidates of one query tend to have similar token sets, so it places records by symmetric Chamfer similarity between documents, which applies to multi-vector records of different lengths.
 \section{Uncertainty-Guided Reranking}
\label{sec:uncertainty}

In this section, we discuss how \system{} models the uncertainty in its estimated scores (Section~\ref{sec:shared-winner}) and uses the model to make two \emph{per-query} decisions: which candidates need any residual data (Section~\ref{sec:adaptive}) and which shortlisted candidates also need the low bits of their residual codes (Section~\ref{sec:progressive}).
Many existing engines instead rerank a fixed number of candidates for every query~\cite{santhanam2022plaid,jaasaari2026lemur,tian2026gem,chen2026chimera}; at the same Recall@100 target of 0.99, combining these two decisions reduces residual data read per query by 40--54\% (Table~\ref{tab:hybrid-reranking}).

\textbf{Existing approaches.}
In single-vector search, RaBitQ bounds the error of each estimated inner product and reranks only the candidates that the bound does not rule out~\cite{gao2024rabitq}.
Its extensions~\cite{gao2024extendedrabitq,xu2026rabitqssd} use the same bound to decide whether to read the rest of a candidate's code, in memory or on SSD.
RaBitQ~\cite{gao2024rabitq} shows that the quantization error is isotropic, with mean zero and a Gaussian-like tail, because it applies a random rotation before quantization.
\system's uncertainty-guided reranking leverages this property for multi-vector search, where
a MaxSim score adds one inner product per query token, and query tokens that share their best-matching document token have correlated errors.
The shared-winner model below accounts for this correlation.

\subsection{Shared-Winner Error Model}
\label{sec:shared-winner}
\textbf{RaBitQ score estimates.}
RaBitQ applies the same orthogonal rotation $P$ to each query token and document token and quantizes the coordinates of $Pd/\lVert d\rVert$. With $B=9$ bits per coordinate and rotated query vector $q'=Pq$, the score estimate is
\begin{equation}
\langle q,d\rangle\approx\lVert d\rVert f\left(2^{B-1}\langle s,q'\rangle+\langle r,q'\rangle-\tfrac{2^B-1}{2}\langle\mathbf{1},q'\rangle\right),
\label{eq:rabitq-terms}
\end{equation}
where $s$ holds the sign bits of the rotated coordinates, $r$ the remaining eight bits of each coordinate, and $f$ is the document token's rescaling factor. The first inner product scores the sign bits used in filtering. The second gives the additional information available to reranking~\cite{gao2024extendedrabitq,rabitq_library}. ColBERTv2 embeddings have unit norm, so \system{} omits the norms. For these embeddings, one-bit filtering uses a shared scale per query, while reranking uses the per-token factor $f$ stored in the high plane.

With $h$ and $\ell$ the high and low four bits of each residual coordinate, $r=16h+\ell$, so the residual contribution has two terms:
\begin{equation}
\langle r,q'\rangle=16\langle h,q'\rangle+\langle\ell,q'\rangle.
\label{eq:rabitq-split}
\end{equation}

With $B=9$, the sign term of Equation~\ref{eq:rabitq-terms} and the high term of Equation~\ref{eq:rabitq-split} combine as $2^{8}\langle s,q'\rangle + 16\langle h,q'\rangle = 16\langle 16s+h,q'\rangle$.  One byte holding $16s+h\in[0,31]$ per coordinate therefore lets a single matrix product compute both terms (Section~\ref{sec:amx}).

\textbf{Quantization error of a single token.}
Let $e_t$ denote the {\em quantization error} of a document token $t$, the difference between $t$ and the vector its code represents when the code is used at less than full precision. We model this error as isotropic, so we assume that:
\begin{itemize}[leftmargin=2.2em]
\item[(A1)] The quantization error $e_t$ of each document token $t$ has mean zero and covariance $\sigma_t^2 I$.
\end{itemize}
The variance $\sigma_t^2$ depends on which bits of the code are missing.
For one-bit codes, \system{} uses one fitted variance for every token (Section~\ref{sec:adaptive}), and for the high plane, the variance follows from the unread low bits (Section~\ref{sec:progressive}).
When \system{} scores $t$ against a query token $q_i$, the error of that score is $\langle q_i,e_t\rangle$, which under (A1) has mean zero and variance $\sigma_t^2\lVert q_i\rVert_2^2$.

\textbf{MaxSim score error.}
A document's estimated MaxSim score sums one token score per query token.
Each query token $q_i$ keeps its best match among the quantized document tokens, which we call its \emph{winner} $w(i)$, so the error of the estimated score is $\varepsilon=\sum_i\langle q_i,e_{w(i)}\rangle$.
The variance of this sum includes the covariance of every pair of terms, and that covariance depends on whether the two query tokens share a winner.
When $w(i)=w(i')=t$, both terms are computed from the same quantized vector, and under (A1) their covariance is $\sigma_t^2\langle q_i,q_{i'}\rangle$.
The two errors therefore reinforce each other when the query tokens point in similar directions and partly cancel when they point in opposing directions.
To keep only the covariance of shared winners, we make two further assumptions:
\begin{itemize}[leftmargin=2.2em]
\item[(A2)] The quantization errors of different document tokens are uncorrelated, $\operatorname{Cov}(e_t,e_u)=0$ for $t\ne u$.
\item[(A3)] Each query token keeps the same winner when the document is scored at higher precision.
\end{itemize}
\begin{lemma}
\label{lem:shared-winner}
Under (A1)--(A3), the score error $\varepsilon$ has variance
\begin{equation}
\operatorname{Var}(\varepsilon)=\sum_{i,i':\,w(i)=w(i')}\sigma_{w(i)}^2\,\langle q_i,q_{i'}\rangle.
\label{eq:shared-winner-variance}
\end{equation}
\end{lemma}

\begin{proof}
By (A3), the winners at higher precision are the same, so $\varepsilon$ is the error of the MaxSim score.
Its variance is the sum of the covariances of its terms over all pairs $(i,i')$.
For winners $t=w(i)$ and $u=w(i')$, each term is $q_i^{\top}\operatorname{Cov}(e_t,e_u)\,q_{i'}$.
By (A1), it equals $\sigma_t^2\langle q_i,q_{i'}\rangle$ when $t=u$, and by (A2), it vanishes when $t\ne u$.
\end{proof}
We call this the \emph{shared-winner model}.
\system{} computes the query Gram matrix $G_{ii'}=\langle q_i,q_{i'}\rangle$ once per query, so evaluating Equation~\ref{eq:shared-winner-variance} for a document only requires knowing its winners.

\textbf{Reranking and settled ordering.}
The two decisions of this section, which candidates need residual data (Section~\ref{sec:adaptive}) and which also need the low bits (Section~\ref{sec:progressive}), both compare a candidate with the document at a rank cutoff, such as the $k$-th result, and ask whether reranking could swap the two.
Let $A$ be the one with the higher estimated score and $B$ the other, with estimated scores $\hat S_A\geq\hat S_B$ and error variances $\sigma_A^2$ and $\sigma_B^2$ from Lemma~\ref{lem:shared-winner}.
Two documents share no tokens, so by (A2) the error of the gap $\hat S_A-\hat S_B$ has variance $\sigma_A^2+\sigma_B^2$.
We assume:
\begin{itemize}[leftmargin=2.2em]
\item[(A4)] The error of such a gap is approximately normal. \end{itemize}
The order of $A$ and $B$ is then \emph{settled} at confidence $C$, meaning that reranking swaps them with probability at most $1-C$, when
\begin{equation}
\hat S_A-\hat S_B\ >\ z_C\sqrt{\sigma_A^2+\sigma_B^2},
\label{eq:settled}
\end{equation}
where $z_C$ is the standard normal quantile at $C$.
Adaptive shortlisting tests one-bit scores with $C=\Cshortlist$ (Section~\ref{sec:adaptive}), and progressive reranking checks high-plane scores with $C=\Clow$ (Section~\ref{sec:progressive}).

\subsection{Adaptive Shortlist}
\label{sec:adaptive}
\textbf{Shortlist rule.}
During filtering, \system approximates the variance of the quantization error for any one-bit token using a constant $\gamma$, such that  $\sigma_t^2=\gamma^2$.
By Lemma~\ref{lem:shared-winner} the one-bit score error of a document $D$ has variance $\gamma^2 V_D$, where 
${V_D=\sum_{i,i':\,w(i)=w(i')}\langle q_i,q_{i'}\rangle}$. 
A candidate $D$ below rank~$k$ is reranked when its order is {\em not settled}, so by Equation~\ref{eq:settled} its one-bit score satisfies
\begin{equation}
\hat S_D\ \geq\ \hat S_{(k)}-z_{\Cshortlist}\sqrt{\gamma^2\,V_{(k)}+\gamma^2\,V_D},
\label{eq:adaptive-cut}
\end{equation}
where $\hat S_{(k)}$ and $\gamma^2 V_{(k)}$ belong to the document at rank~$k$. \system{} computes $V_{(k)}$ exactly and estimates $V_D$ by sampling.

\textbf{Estimating $\gamma$.}
\system{} fits $\gamma$ once per index on held-out queries (Table~\ref{tab:datasets}, set 1). For each query's 600 best candidates by one-bit score, it regresses their full-code scores on their one-bit scores; $\gamma^2$ is then the mean squared residual divided by $V_D$, converted to one-bit units by the fitted slope.
Fitting avoids storing the per-token rescaling factor that RaBitQ's analytical error needs, 4 bytes per 16-byte one-bit code.
\system{} uses $\gamma=0.23$, slightly above the fitted value of 0.22 on all three corpora.

\textbf{Estimating $V_D$.}
Computing $V_D$ for all $\Kref$ candidates is expensive, 
so \system{} estimates it by sampling: it replaces $V_D$ in Equation~\ref{eq:adaptive-cut} by $\bar V$, the mean $V_D$ of eight documents uniformly sampled from the top~$k$. Section~\ref{sec:eval-errmodel} compares it with computing each candidate's $V_D$.

\Needspace{6\baselineskip}
\subsection{Progressive Reranking}
\label{sec:progressive}
To reduce the residual data read for the shortlist, \system{} first reads only the high plane of each shortlisted document and uses the same error model to decide which documents also need the low plane. 

\textbf{High-plane variance.}
Since the shortlist is usually much smaller than the $\Kref$ candidates, \system{} computes each document's own $\sigma_D^2$ instead of an estimate, reusing the query Gram matrix.
To estimate a document's score without its low plane, \system{} models each unread four-bit value $\ell$ as uniform and replaces it with its mean, 7.5, giving the high-plane score $\tilde S$.
The coordinate error $f_t(\ell-7.5)$ then has mean zero and variance $\sigma_{\mathrm{low}}^2 f_t^2$, where $f_t$ is token $t$'s RaBitQ rescaling factor (Equation~\ref{eq:rabitq-terms}) and $\sigma_{\mathrm{low}}^2=21.25$ is the variance of a uniform four-bit value.
(A1) therefore holds with $\sigma_t^2=\sigma_{\mathrm{low}}^2 f_t^2$. Unlike $\gamma$, this variance needs no fitting.
Lemma~\ref{lem:shared-winner} then gives document $D$ the high-plane variance
\begin{equation}
\sigma_D^2=\sigma_{\mathrm{low}}^2\sum_{i,i':\,w(i)=w(i')}f_{w(i)}^2\langle q_i,q_{i'}\rangle.
\label{eq:progressive-variance}
\end{equation}

\begin{figure*}[t]
\centering
\includegraphics[width=\textwidth]{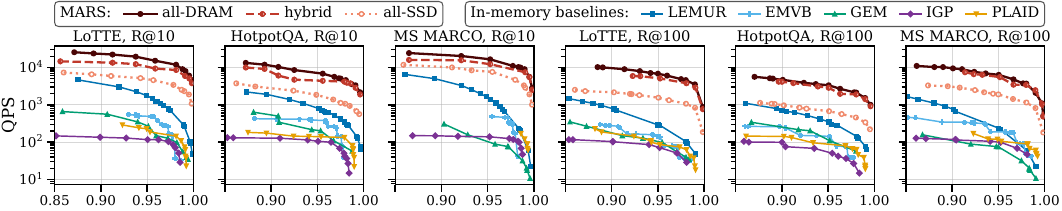}
\caption{Throughput--recall frontiers for Recall@10 (left) and Recall@100 (right).}
\Description{Six panels plot queries per second on a logarithmic scale against recall for LoTTE, HotpotQA, and MS MARCO.
The MARS legend shows all-DRAM as a solid line with filled circles, hybrid as a dashed line with half-filled circles, and all-SSD as a dotted line with open circles.
The second box groups the five in-memory baselines: LEMUR, EMVB, GEM, IGP, and PLAID.
MARS all-DRAM has the highest throughput throughout the plotted ranges.
All curves use runs returning one hundred results.}
\label{fig:e1-colbertv2}
\end{figure*}
\textbf{Low-plane rule.}
Let $r_D$ be document $D$'s rank by high-plane score.
\system{} skips $D$'s low plane when Equation~\ref{eq:settled}, at confidence $\Clow$ (0.99 by default), indicates that the low plane is unlikely to move $D$ across the cutoff. A document below rank~$k$ is compared with the document at rank~$k$, and a document in the top~$k$ with the document at rank~$k+1$:
\begin{equation}
\left\{\begin{alignedat}{2}
\tilde S_{(k)}-\tilde S_D &> z_{\Clow}\sqrt{\sigma_{(k)}^2+\sigma_D^2}
  &\quad& \text{if } r_D > k,\\
\tilde S_D-\tilde S_{(k+1)} &> z_{\Clow}\sqrt{\sigma_D^2+\sigma_{(k+1)}^2}
  && \text{if } r_D \le k.
\end{alignedat}\right.
\label{eq:progressive-apart}
\end{equation}
A skipped document can still end up on the wrong side of the cutoff, yet Section~\ref{sec:eval-rerank} shows empirically that this rarely happens.

\textbf{Ordering the leading results.}
Metrics such as MRR@10 and nDCG@10 depend on the order of the leading results, so \system{} lets the caller choose a number $m$ of leading results, 10 by default, to be ordered by full-code scores even when their membership in the top~$k$ is settled.
To do so, \system reads the low plane of every document in the top~$m$ and of every lower-ranked document whose order relative to rank~$m$ is not settled at confidence $\Clow$.

 \section{Evaluation}
\label{sec:eval}
We organize the evaluation around four research questions.
\begin{itemize}[leftmargin=2.2em,labelwidth=1.8em,labelsep=0.4em,align=left,topsep=2pt,itemsep=1pt,parsep=0pt]
\item[\textbf{RQ1}] Can \system{} serve its token index from SSD at the throughput of in-memory engines at the same recall, and with how much DRAM? \mbox{(Section~\ref{sec:eval-external})}
\item[\textbf{RQ2}] How much do CPU execution \mbox{(Section~\ref{sec:eval-compute})}, SSD placement \mbox{(Section~\ref{sec:eval-ssd})}, and uncertainty-guided reranking \mbox{(Section~\ref{sec:eval-rerank})} each contribute to the speedup?
\item[\textbf{RQ3}] Is the shared-winner error model calibrated, and does it save reads over simpler error models? \mbox{(Section~\ref{sec:eval-errmodel})}
\item[\textbf{RQ4}] Is \system{} practical to deploy, on unseen queries, across drive counts, cores per query, and load, on larger corpora, and in index size and build cost? \mbox{(Sections~\ref{sec:eval-heldout}--\ref{sec:eval-construction})}
\end{itemize}

\subsection{Experimental Setup}
\label{sec:eval-setup}
\textbf{Datasets and metrics.} We evaluate \system{} on LoTTE pooled~\cite{santhanam2022colbertv2}, HotpotQA~\cite{hotpot}, and MS MARCO~\cite{bajaj2016msmarco} with ColBERTv2 embeddings~\cite{santhanam2022colbertv2} (Table~\ref{tab:datasets}). Each index partitions the tokens into 4,096 coarse clusters and 524,288 IVF leaves.
Recall@$k$ is the fraction of the exhaustive FP32 MaxSim top~$k$ that an engine retrieves in its own top~$k$.
Against human judgments, we report Success@5 on LoTTE, nDCG@10 on HotpotQA, and MRR@10 on MS MARCO.

\begin{table}[t]
\centering
\small
\setlength{\tabcolsep}{2pt}
\begin{tabular*}{\columnwidth}{@{\extracolsep{\fill}}l rr l r l r@{}}
\toprule
& & & \multicolumn{2}{c}{Evaluation} & \multicolumn{2}{c}{Held-out} \\
\cmidrule(lr){4-5}\cmidrule(l){6-7}
Corpus & Docs & Tokens & Query set & Queries & Query set & Set 1/2 \\
\midrule
LoTTE & 2.43\,M & 266\,M & dev search & 2,931 & dev forum & 3,000/3,000 \\
HotpotQA & 5.23\,M & 283\,M & test & 7,405 & dev & 3,000/2,447 \\
MS MARCO & 8.84\,M & 597\,M & dev.small & 6,980 & other dev & 3,000/3,000 \\
\bottomrule
\end{tabular*}
\caption{Corpora and query sets.}
\label{tab:datasets}
\end{table}
 \textbf{Testbed and implementation.} All experiments run on an AWS i7i.metal-24xl instance with a 48-core (96-thread) Intel Xeon Platinum 8559C CPU with AVX-512 and AMX, 768\,GiB of DRAM, and six 3.75\,TB NVMe SSDs that deliver 26.4\,GB/s and 3.22 million 4\,KiB reads per second (fio).
\system{} is written in C++ and compiled with GCC~13 at \texttt{-O3} on Ubuntu 24.04. It reads the SSD tiers with io\_uring~\cite{axboe2019iouring}, keeping up to 512 reads in flight per worker; each completed read is scored in place and replaced by a new one, so reading and scoring overlap, and reads of adjacent pages are merged.

\textbf{Index placements.} \emph{All-DRAM} keeps the whole index in memory, \emph{hybrid} moves the residuals to SSD, and \emph{all-SSD} also moves the filtering tiers.
The router, metadata, and buffers stay in DRAM.

\begin{figure*}[t]
\centering
\includegraphics[width=\textwidth]{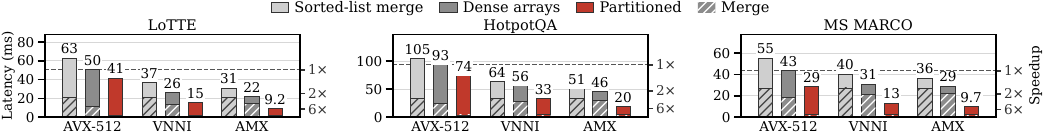}
\caption{All-DRAM mean query latency at Recall@100 $\geq 0.95$, with 48 concurrent queries, one per core. Hatching marks the time spent merging token matches into document scores. Speedup is relative to \baseline.}
\Description{One row of three bar panels, one per corpus, mean milliseconds per query.
Each panel groups the AVX-512, VNNI, and AMX kernels, each with three bars: the sorted-list merge (light grey), dense arrays (dark grey), and partitioned reduction (red). A hatched segment at the bottom of each bar marks the time spent merging token matches into document scores. A right axis marks 1, 2, and 6 times faster than AVX-512 with dense arrays, and a dashed line across each panel marks 1 times, the height of that bar.
On LoTTE they take 63, 50, and 41 ms with AVX-512, 37, 26, and 15 ms with VNNI, and 31, 22, and 9.2 ms with AMX; on HotpotQA 105, 93, and 74, 64, 56, and 33, and 51, 46, and 20 ms; on MS MARCO 55, 43, and 29, 40, 31, and 13, and 36, 29, and 9.7 ms.}
\label{fig:kernels}
\end{figure*}

\textbf{Baselines.} PLAID~\cite{santhanam2022plaid}, IGP~\cite{bian2025igp}, GEM~\cite{tian2026gem}, LEMUR~\cite{jaasaari2026lemur}, and EMVB~\cite{nardini2024emvb} keep their indexes in DRAM and search the same embeddings.
For each, we search around its published defaults with 48 and 96 threads and report the highest throughput that meets each recall target.
WARP~\cite{scheerer2025warp} uses its own XTR encoder, so we compare it by judged relevance (Table~\ref{tab:relevance}).
\baseline follows Chimera's fine-grained filtering pipeline~\cite{chen2026chimera}: RaBitQ-Library's AVX-512 kernels~\cite{rabitq_library}, aggregation in arrays indexed by document ID, and full residuals for a fixed-length shortlist.
In Table~\ref{tab:ladder}, its all-DRAM row uses the settings of Figure~\ref{fig:kernels}, and its all-SSD row uses the document-ID-ordered index at its Table~\ref{tab:retuned} settings.
ESPN and STELLAR (Table~\ref{tab:positioning}) also read reranking embeddings from SSD, but ESPN requires a GPU, and STELLAR retrieves page images with its own fine-tuned encoder, beyond the scope of this work on text retrieval; we do not include them as baselines.

\textbf{Tuning and measurement.} For each corpus, placement, and target, we tune the leaves probed per query token ($\nprobe$), the candidates for document-level filtering ($\Kref$), and the shortlist confidence ($\Cshortlist$), fix the low-bit confidence ($\Clow$) at 0.99, and select the fastest setting that meets the target on the evaluation queries.
Throughput is the median of three closed-loop runs, excluding query encoding. Because the drives slow down under hours of sustained reads (Section~\ref{sec:conclusion}), we rewrite the index files before each SSD measurement, for every system.
\system runs one query per thread, on 96 threads for all-DRAM and hybrid and 48 for all-SSD, where more threads do not help; memory is peak proportional set size.

\subsection{Comparison with State-of-the-Art Methods}
\label{sec:eval-external}
 
At Recall@100 $\geq 0.95$, all-DRAM \system{} delivers $11.1$--$29.8\times$ the throughput of LEMUR, the fastest in-memory engine, and all-SSD \system{} still delivers $2.0$--$7.9\times$ with under 2\,GiB (Table~\ref{tab:ladder}).
Across the full frontiers (Figure~\ref{fig:e1-colbertv2}), the advantage narrows at lower recall on HotpotQA, where \system{} matches LEMUR at about 1,100 queries per second at Recall@100 of 0.86.
\begin{table}[t]
\centering
\small
\setlength{\tabcolsep}{1.4pt}
\begin{tabular}{@{}l@{\hspace{6pt}}rcr@{\hspace{6.4pt}}rcr@{\hspace{6.4pt}}rcr@{}}
\toprule
 & \multicolumn{3}{c}{LoTTE} & \multicolumn{3}{c}{HotpotQA} & \multicolumn{3}{c}{MS MARCO} \\
\cmidrule(lr){2-4}\cmidrule(lr){5-7}\cmidrule(l){8-10}
System & QPS & Speedup & GiB & QPS & Speedup & GiB & QPS & Speedup & GiB \\
\midrule
\multicolumn{10}{@{}l}{\textbf{\system{}}} \\
\hspace{2pt}all-DRAM & 7,400 & $25.5\times$ & 44 & 3,699 & $11.1\times$ & 55 & 7,108 & $29.8\times$ & 111 \\
\hspace{2pt}hybrid & 5,396 & $18.6\times$ & 15 & 3,102 & $9.3\times$ & 15 & 6,162 & $25.9\times$ & 27 \\
\hspace{2pt}all-SSD & 1,544 & $5.3\times$ & 1.2 & 668 & $2.0\times$ & 1.9 & 1,886 & $7.9\times$ & 1.8 \\
\midrule
\multicolumn{10}{@{}l}{\textbf{\baseline}} \\
\hspace{2pt}all-DRAM & 1,032 & $3.6\times$ & 51 & 572 & $1.7\times$ & 61 & 1,112 & $4.7\times$ & 120 \\
\hspace{2pt}all-SSD & 911 & $3.1\times$ & 3.1 & 216 & $0.6\times$ & 7.9 & 859 & $3.6\times$ & 8.1 \\
\midrule
LEMUR & 290 & $1.0\times$ & 134 & 334 & $1.0\times$ & 151 & 238 & $1.0\times$ & 312 \\
EMVB & 139 & $0.5\times$ & 48 & 143 & $0.4\times$ & 52 & 185 & $0.8\times$ & 90 \\
GEM & 98 & $0.3\times$ & 134 & 110 & $0.3\times$ & 143 & 75 & $0.3\times$ & 300 \\
IGP & 72 & $0.2\times$ & 117 & 51 & $0.2\times$ & 123 & 100 & $0.4\times$ & 175 \\
PLAID & 87 & $0.3\times$ & 31 & 80 & $0.2\times$ & 41 & 106 & $0.4\times$ & 46 \\
\bottomrule
\end{tabular}
\caption{Throughput at Recall@100 $\geq 0.95$, speedup over LEMUR, and peak DRAM (GiB).}
\label{tab:ladder}
\label{fig:ladder}
\label{tab:e1-targets}
\end{table}
 
\textbf{CPU work limits in-memory engines.} With the index in DRAM, an engine's throughput depends on how much CPU work each query takes. \baseline{} and \system{} use the same fine-grained filtering, yet \system{} delivers 6.4--7.2$\times$ the throughput (Table~\ref{tab:ladder}), mostly due to its CPU execution (4.5--5.5$\times$ lower mean latency without uncertainty-guided reranking, Section~\ref{sec:eval-compute}).

\textbf{SSD bandwidth limits \system{}.} Once CPU work is cut, the drives become the limit. On MS~MARCO, they supply 26.4\,GB/s, about a quarter of the 111\,GB/s that \system{}'s all-DRAM throughput would need (Figure~\ref{fig:motivation}), so all-SSD \system{} keeps 18--27\% of its all-DRAM throughput, and that throughput grows almost linearly with the number of drives (Section~\ref{sec:eval-drives}). Keeping only the filtering tiers in DRAM (\emph{hybrid}), which account for most of the bytes read, preserves 73--87\% of all-DRAM throughput with 25--33\% of its DRAM.

\textbf{DRAM stays flat when serving the index from SSD.} All-SSD \system{} keeps only the router, metadata, and buffers in memory, so its footprint stays under 2\,GiB from 266 to 597 million tokens, 77--174$\times$ less than LEMUR's, which grows from 134 to 312\,GiB.

\textbf{Fine-grained filtering brings its own challenges.} Built from prior components, \baseline reaches only 1.7--4.7$\times$ LEMUR's throughput in DRAM and falls to $0.6\times$ on HotpotQA with all tiers on SSD (Table~\ref{tab:ladder}). Its merge takes 18 of 43\,ms per query on MS~MARCO, which \system{}'s partitioned reduction cuts to 2.3\,ms (one query per core). On SSD, HotpotQA needs the most candidates ($\Kref=5{,}200$ versus 1,800--3,200),
and their scattered records cost about 7,400 requests per query. Similarity order cuts this to about 4,600, and with page-mates, missing-token fill, and \system{}'s CPU execution, HotpotQA's all-SSD throughput rises to $1.9\times$ LEMUR's, and to $2.0\times$ with uncertainty-guided reranking (Table~\ref{tab:retuned}). Sections~\ref{sec:eval-compute}--\ref{sec:eval-rerank} measure each technique's contribution to the speedup.

\textbf{Matched relevance.} Against human judgments, the speedup is even larger. We select LEMUR's fastest setting within 0.01 of exhaustive MaxSim's judged relevance. At settings that match it, all-SSD \system{} delivers $4.1$--$14.0\times$ LEMUR's throughput (Table~\ref{tab:relevance}). LEMUR's throughput barely changes with the easier target, from 334 to 349 queries per second on HotpotQA, whereas \system{}'s cost scales with how much it searches: matching LEMUR's nDCG@10 takes 8 leaves per query token instead of 81, which significantly reduces search time. WARP, with its native XTR encoder, reaches slightly lower relevance on every corpus at 0.1--0.8$\times$ LEMUR's throughput.

\begin{table}[!tb]
\centering
\small
\setlength{\tabcolsep}{0.8pt}
\begin{tabular*}{\columnwidth}{@{\extracolsep{\fill}}l rcr@{\hspace{7pt}}rcr@{\hspace{7pt}}rcr@{}}
\toprule
 & \multicolumn{3}{c}{LEMUR} & \multicolumn{3}{c}{WARP-XTR} & \multicolumn{3}{c}{\system{} all-SSD} \\
\cmidrule(lr){2-4}\cmidrule(lr){5-7}\cmidrule(l){8-10}
Corpus & QPS & Speedup & Rel. & QPS & Speedup & Rel. & QPS & Speedup & Rel. \\
\midrule
LoTTE & 1,774 & $1.0\times$ & 0.69 & 193 & $0.1\times$ & 0.67 & 7,331 & $4.1\times$ & 0.69 \\
HotpotQA & 349 & $1.0\times$ & 0.66 & 288 & $0.8\times$ & 0.61 & 4,893 & $14.0\times$ & 0.66 \\
MS MARCO & 1,414 & $1.0\times$ & 0.39 & 245 & $0.2\times$ & 0.37 & 9,937 & $7.0\times$ & 0.39 \\
\bottomrule
\end{tabular*}
\caption{Throughput and relevance. All-SSD \system{} matches or exceeds LEMUR's relevance; speedups are over LEMUR.}
\label{tab:relevance}
\end{table}
 
\subsection{CPU Execution}
\label{sec:eval-compute}
Figure~\ref{fig:kernels} crosses three scoring kernels (AVX-512, as in \baseline; VNNI; and AMX) with three ways to merge token matches into document scores: WARP's two-stage sorted-list merge~\cite{scheerer2025warp}, dense arrays indexed by document ID as in Chimera, and \system{}'s partitioned reduction. All run at fixed search settings with all tiers in DRAM. Together, AMX and partitioned reduction cut \baseline's mean query latency by 4.5--5.5$\times$ across the three corpora.

\textbf{Faster scoring exposes reduction.} With dense arrays, AMX lowers query latency, making the merge the most expensive step: its share of query time grows from 22--42\% under AVX-512 to 64--77\% under AMX across the three corpora (Figure~\ref{fig:kernels}). A slow merge also hides differences between kernels: VNNI delivers 82--93\% of AMX's throughput with dense arrays, but only 60--73\% with partitioned reduction. Dense arrays beat the sorted-list merge on all three corpora by avoiding intermediate lists.

\textbf{Partitioning keeps reduction in cache.} \system{} groups matches by document range (Section~\ref{sec:reduce}), so each range's updates fit in a cache-sized array and one pass computes the maxima and sums. On LoTTE, this lowers latency from 22 to 9.2\,ms, about 60\% below dense arrays; on HotpotQA and MS~MARCO, it cuts latency by more than half, while the merge falls to 1.7--4.0\,ms per query. Partitioning matches during the scan costs 0.5--1.3\,ms per query, which shortens the merge by 12--26\,ms. Profiled with one query per core, partitioned reduction incurs 19--29$\times$ fewer L2 misses and 34--67$\times$ fewer last-level cache misses than dense arrays. Computing the maxima and sums in one pass rather than two shortens the merge by 11--27\%.

\begin{table}[t]
\centering
\small
\setlength{\tabcolsep}{2.5pt}
\begin{tabular*}{\columnwidth}{@{\extracolsep{\fill}}l rr rr rr@{}}
\toprule
 & \multicolumn{2}{c}{LoTTE} & \multicolumn{2}{c}{\makebox[0pt]{HotpotQA}} & \multicolumn{2}{c}{\makebox[0pt]{MS MARCO}} \\
\cmidrule(lr){2-3}\cmidrule(lr){4-5}\cmidrule(l){6-7}
Recall@100 $\ge$ & 0.95 & 0.99 & 0.95 & 0.99 & 0.95 & 0.99 \\
\midrule
\baseline & 1.00 & 1.00 & 1.00 & 1.00 & 1.00 & 1.00 \\
\quad + AMX, partitioned reduction & 1.29 & 1.26 & 1.25 & 1.04 & 1.19 & 1.39 \\
\midrule
\quad + similarity order & 1.43 & 1.42 & 1.52 & 1.40 & 1.43 & 1.61 \\
\quad + page-mates & 1.43 & 1.41 & 2.33 & 1.53 & 1.74 & 1.76 \\
\quad + missing-token fill & 1.54 & 1.63 & 2.88 & 2.12 & 1.88 & 1.99 \\
\midrule
\quad + adaptive shortlist & 1.58 & 1.74 & 2.99 & 2.21 & 2.08 & 2.16 \\
\quad + progressive reranking & \textbf{1.71} & \textbf{1.87} & \textbf{3.12} & \textbf{2.31} & \textbf{2.18} & \textbf{2.26} \\
\bottomrule
\end{tabular*}
\caption{Cumulative throughput speedup over all-SSD \baseline (first row). Each row adds one technique; bold marks \system's default configuration.}
\label{tab:retuned}

\end{table}
\subsection{SSD Placement}
\label{sec:eval-ssd}
Table~\ref{tab:retuned} adds \system{}'s techniques one at a time to all-SSD \baseline, tuning each to the same recall target; together they deliver 1.7--3.1$\times$ its throughput at Recall@100 $\geq 0.95$ and 1.9--2.3$\times$ at 0.99.

\textbf{Faster CPU work raises delivered bandwidth.} On LoTTE at the 0.95 setting, \system{}'s CPU execution leaves \baseline's reads unchanged, yet raises delivered bandwidth from 14.7 to 18.9\,GB/s and throughput by 29\%, because each worker spends less time computing between reads. Across the corpora and targets, the CPU changes alone raise all-SSD throughput by 4--39\%.

 \textbf{Similarity order cuts SSD requests.} Across all three corpora, ordering both IVF leaves and document records by similarity at fixed settings for Recall@100 of 0.99 reduces SSD requests by 23--39\% and bytes read by 3--9\%, raising throughput by 12--26\% with identical results. Small reads hit the drives' request limit before their bandwidth limit (3.22 million 4\,KiB reads per second supply only 13.2 of 26.4\,GB/s), so fewer requests raise throughput even when the bytes read barely change.

\textbf{Page-mates and missing-token fill improve recall.} At fixed settings, page-mates (Section~\ref{sec:storage}) and missing-token fill (Section~\ref{sec:reduce}) each improve recall while changing throughput by less than 3\%; their gains in Table~\ref{tab:retuned} come when that recall lets a cheaper setting reach the target. They matter most on HotpotQA, which needs the most candidates (Section~\ref{sec:eval-external}): together they raise its speedup at 0.95 from 1.5$\times$ to 2.9$\times$.

\begin{table}[!t]
\centering
\small
\setlength{\tabcolsep}{1.1pt}
\begin{tabular*}{\columnwidth}{@{\extracolsep{\fill}}cc rr rr rr@{}}
\toprule
\multicolumn{2}{c}{Technique} & \multicolumn{2}{c}{LoTTE} & \multicolumn{2}{c}{HotpotQA} & \multicolumn{2}{c}{MS MARCO} \\
\cmidrule(r){1-2}\cmidrule(lr){3-4}\cmidrule(lr){5-6}\cmidrule(l){7-8}
\begin{tabular}[b]{@{}c@{}}Adaptive\\shortlist\end{tabular} & \begin{tabular}[b]{@{}c@{}}Progressive\\reranking\end{tabular} & \begin{tabular}[b]{@{}r@{}}Read\\(MB)\end{tabular} & \raisebox{0.5\normalbaselineskip}{QPS} & \begin{tabular}[b]{@{}r@{}}Read\\(MB)\end{tabular} & \raisebox{0.5\normalbaselineskip}{QPS} & \begin{tabular}[b]{@{}r@{}}Read\\(MB)\end{tabular} & \raisebox{0.5\normalbaselineskip}{QPS} \\
\midrule
\ding{55} & \ding{55} & 7.5 & 2,448 & 14.4 & 1,367 & 6.3 & 2,268 \\
\ding{51} & \ding{55} & 6.9 & 2,954 & 11.5 & 1,510 & 4.4 & 2,909 \\
\ding{51} & \ding{51} & 4.5 & 3,078 &  7.3 & 1,498 & 2.9 & 2,812 \\
\bottomrule
\end{tabular*}
\caption{Reranking in the hybrid at Recall@100 $\geq 0.99$.}
\label{tab:hybrid-reranking}
\end{table}
\begin{figure}[t]
\centering
\includegraphics{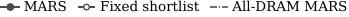}\\[1pt]
\includegraphics{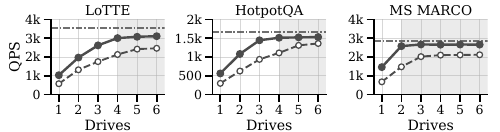}
\caption{Hybrid throughput at 0.99 \mbox{Recall@100} by SSD count. Shading starts where \system{} reaches 95\% of its six-drive QPS.}
\Description{Three panels, one per corpus, plotting hybrid queries per second against one to six drives at Recall@100 0.99. MARS as a solid line levels off, reaching 95 percent of its six-drive throughput with four drives on LoTTE and HotpotQA and two on MS MARCO, where a gray shading begins, at 3,109, 1,531, and 2,661 queries per second with six drives; a fixed shortlist with full residuals as a dashed line with open markers stays below it; a dash-dotted line marks MARS with every tier in DRAM, 3,553, 1,658, and 2,842 queries per second; MARS is 1.8, 1.9, and 2.2 times faster with one drive and 1.3, 1.1, and 1.3 times faster with six, in corpus order.}
\label{fig:drives-hyb}
\end{figure}
 \begin{figure*}[t]
\centering
\includegraphics{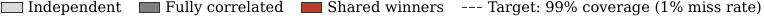}\\[1pt]
\begin{subfigure}[t]{0.245\textwidth}
\centering
\includegraphics[width=\linewidth]{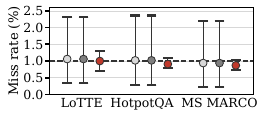}
\caption{Shortlisting miss rate}
\label{fig:errmodel-sl-cov}
\end{subfigure}\hfill
\begin{subfigure}[t]{0.245\textwidth}
\centering
\includegraphics[width=\linewidth]{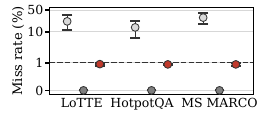}
\caption{Low-bit miss rate}
\label{fig:errmodel-rr-cov}
\end{subfigure}\hfill
\begin{subfigure}[t]{0.245\textwidth}
\centering
\includegraphics[width=\linewidth]{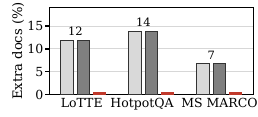}
\caption{Extra shortlisted documents}
\label{fig:errmodel-sl-docs}
\end{subfigure}\hfill
\begin{subfigure}[t]{0.245\textwidth}
\centering
\includegraphics[width=\linewidth]{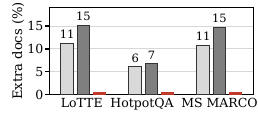}
\caption{Extra low-bit reads}
\label{fig:errmodel-rr-docs}
\end{subfigure}
\caption{Error models on held-out queries. (a, b) Overall miss rate (dot) and its range across four groups ordered by winner sharing (ticks). (c, d) Additional documents shortlisted and read at low bits, relative to shared winners at matched recall.}
\Description{One row of four panels for LoTTE, HotpotQA, and MS MARCO, each comparing the independent, fully correlated, and shared-winner error models. Panels (a) and (b) plot the miss rate (100\% minus coverage) as a dot for all queries or documents and ticks for its range across quartiles of winner sharing, with a dashed line at a 1\% miss rate (99\% coverage).
(a) One-bit shortlisting: shared winners 99.0, 99.1, and 99.1\% coverage overall; independent and fully correlated both 98.9, 99.0, and 99.1\%; ranges: shared winners 98.7--99.3, 98.9--99.2, and 99.0--99.3\%; independent and fully correlated both 97.7--99.7, 97.6--99.7, and 97.8--99.8\%.
(b) High-plane reads, on an axis linear below a 1\% miss rate and logarithmic above: shared winners 99.1\% overall on every corpus; independent 78.5, 86.3, and 71.6\%; ranges: shared winners 99.0--99.1\% on every corpus; independent 66.7--88.5, 77.2--93.7, and 60.8--81.9\%; fully correlated 100\%.
Panels (c) and (d) plot the extra work of each alternative over shared winners at matched recall, in percent, with each bar labeled; shared winners, the baseline, are a red mark at zero. (c) Shortlisted documents: independent and fully correlated both 12, 14, and 7\%. (d) Documents reading low bits: independent 11, 6, and 11\%; fully correlated 15, 7, and 15\%.}
\label{fig:errmodel}
\end{figure*}
\subsection{Uncertainty-Guided Reranking}
\label{sec:eval-rerank}

 We evaluate uncertainty-guided reranking in the hybrid, where reranking reads residuals from SSD. Adaptive shortlisting and progressive reranking together cut residual reads per query by 40--54\% at Recall@100 $\geq 0.99$ (Table~\ref{tab:hybrid-reranking}), raising hybrid throughput $1.8$--$2.2\times$ on a single drive (Figure~\ref{fig:drives-hyb}); with all tiers on SSD, where filtering reads dominate, they add 8--16\% (Table~\ref{tab:retuned}).

\textbf{Adaptive shortlisting reduces reads and computation.} Each dropped candidate saves residual reads and scoring work, but dropping one that belongs in the top~$k$ lowers recall. With fixed and adaptive shortlists tuned separately to the same 0.99 Recall@100 target, adaptive shortlisting reads 8--30\% fewer bytes and raises hybrid throughput by 10--28\% (Table~\ref{tab:hybrid-reranking}).

\textbf{Progressive reranking cuts reads without losing recall.} At the same shortlist settings, progressive reranking reads 34--37\% fewer bytes than reading every shortlisted document's full residual (Table~\ref{tab:hybrid-reranking}). With all tiers in DRAM, reading only the high plane would lower Recall@100 by 1.0--1.6 points at the 0.95 target. Progressive reranking with $\Clow=0.99$ instead reads the low plane for 9--13\% of shortlisted documents, stays within 0.0001 of full-code Recall@100 at the 0.95 and 0.98 targets, and returns the same ordered top ten for 99.8\% of queries. Of the documents whose low plane is skipped, at most 0.003\% end up on the wrong side of the cutoff on held-out queries, affecting 0.3--0.4\% of queries.
The saved bytes raise throughput only when SSD throughput is the limit. In the hybrid with six drives, throughput is unchanged on average across the three corpora, because \system{} still scores every shortlisted candidate's high plane and issues extra requests for low planes. 

\textbf{Uncertainty-guided reranking matters most with few drives.} We compare \system{} with a fixed shortlist that reads every candidate's full residual, each tuned separately (Figure~\ref{fig:drives-hyb}).
With one drive, both are limited by SSD throughput, and \system{} reads 40--54\% fewer residual bytes per query and serves $1.8$--$2.2\times$ the queries per second. \system{} levels off at four drives on LoTTE and HotpotQA and at two on MS~MARCO (shaded), gaining at most 3.5\% beyond that point, where CPU computation becomes the bottleneck.

\subsection{Error Model Calibration}
\label{sec:eval-errmodel}
We compare the shared-winner model (Section~\ref{sec:shared-winner}), whose error variances drive both read decisions, with two simpler variants that treat the errors of all terms as independent, which underestimates the uncertainty, or as perfectly correlated, which overestimates it (Figure~\ref{fig:errmodel}). We replay both read decisions offline at each corpus's all-DRAM 0.95 setting, fit error scales and settings on held-out set~1, and report set~2 at a 99\% confidence level. 

\textbf{Shared winners keep margins calibrated.} For one-bit shortlisting, both variants reduce to one constant margin, since every ColBERTv2 query has 32 unit-length tokens. 
This margin covers only 97.6--97.8\% for queries whose top documents share many winners and up to 99.8\% for those that share few. 
For the high plane, independent intervals miss far more often than 1\% of the time, and fully correlated ones never miss because they overestimate the error. Shared-winner margins stay close to 99\% in every group. Tuned to the same recall, the alternatives shortlist 7--14\% more documents and read low bits for 6--15\% more documents.

\textbf{How well the assumptions hold.} 
For (A1), RaBitQ shows that its random rotation makes the one-bit estimate unbiased with a sharp error bound independent of the query's direction~\cite{gao2024rabitq}; for the high plane, (A1) follows from the uniform model of Section~\ref{sec:progressive}, which the low-bit coverage in Figure~\ref{fig:errmodel-rr-cov} tests. For (A2), covariance between winners is small for the high plane (1.0--2.0\% of a document's error variance) but not for one-bit codes (17.8--26.3\%), mostly because similar query tokens select different but similar document tokens. Because the one-bit scale $\gamma$ is fitted to the observed errors, it nonetheless absorbs this covariance on average: modeling it explicitly changes the shortlist length by less than 1\% at matched recall, so \system{} does not model it. The coverage measurements compare against full-code scores with their own winners, so they include (A3). For (A4), $\Cshortlist$ of 0.99, 0.95, and 0.90 gives margins covering 99.0--99.1\%, 95.4--95.8\%, and 90.9--91.6\% of the candidates below rank~$k$. Computing each candidate's own $V_D$ instead of the sampled $\bar V$ would need 0.4--2.2\% more candidates at matched recall.

\subsection{Unseen Queries}
\label{sec:eval-heldout}
To evaluate whether settings tuned on past queries hold for new ones, we tune all-SSD \system{} on held-out set~1 (Table~\ref{tab:datasets}), selecting for each corpus and target the fastest setting whose mean Recall@100 exceeds the target by at least two standard errors, and measure Recall@100 on the disjoint set~2. \system{} met five of six targets, reaching 0.951--0.955 at 0.95 on all three corpora and 0.981--0.982 at 0.98 on LoTTE and MS~MARCO; on HotpotQA, its 0.98 setting reached 0.979. The two-standard-error margin thus transfers well.

 \subsection{Scaling and Latency}
\label{sec:eval-drives}
\label{sec:eval-latency}

\begin{figure}[t]
\centering
\includegraphics{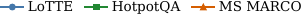}\\[1pt]
\includegraphics{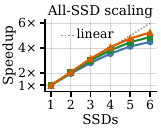}\hfill
\includegraphics{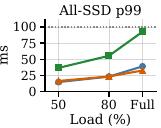}\hfill
\includegraphics{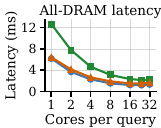}
\caption{Left to right: all-SSD speedup over one SSD, all-SSD p99 latency by load, and all-DRAM single-query latency.}
\Description{Three panels. (a) All-SSD throughput at Recall@100 0.99 relative to one SSD, against one to six SSDs, for LoTTE, HotpotQA and MS MARCO, below a dotted linear-scaling line; at six SSDs they reach 4.5, 4.9 and 5.3 times. (c) All-DRAM mean query latency against 1 to 32 cores per query, one query at a time; latency falls from 6.2, 12.6 and 6.4 ms on one core to 1.2, 2.3 and 1.5 ms at 16 cores and changes little beyond. Middle: all-SSD p99 latency at 50\% and 80\% of capacity and at full load: 15, 23 and 39 ms on LoTTE, 37, 56 and 93 ms on HotpotQA, and 16, 23 and 33 ms on MS MARCO, all below a dotted 100 ms line.}
\label{fig:drives-ssd}
\label{fig:scaling}
\end{figure}

\noindent\textbf{All-SSD throughput scales with drives.} We spread the index across one to six drives and keep the search settings fixed at the 0.99 recall target (Figure~\ref{fig:scaling}, left). With all tiers on SSD, six drives deliver $4.5$--$5.3\times$ the throughput of one, reading 19.6--22.6\,GB/s. 

\noindent\textbf{Tail latency stays under 100\,ms under load.} With all tiers on SSD and Poisson arrivals at 50\% and 80\% of capacity, p99 latency including queueing is 14.6--36.7\,ms and 23.1--55.5\,ms (Figure~\ref{fig:scaling}, middle); at full load, it reaches 32.6--93.0\,ms.

\noindent\textbf{Single-query latency drops to a few milliseconds.} With all tiers in DRAM, at \system{}'s tuned 0.95 setting and one query at a time, 16 cores per query lower average latency to 1.2--2.3\,ms (Figure~\ref{fig:scaling}, right); more cores barely help, since routing and merging dominate.

\subsection{Larger Corpora}
\label{sec:eval-large}
\begin{figure}[t]
\centering
\includegraphics{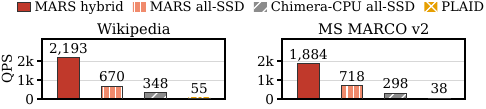}
\caption{Throughput on larger corpora, Recall@100 $\geq 0.95$.}
\Description{One bar chart with a group per corpus, queries per second on a linear scale at Recall@100 0.95. Wikipedia: MARS hybrid 2,193, MARS all-SSD 670, Chimera-CPU all-SSD 348, PLAID in DRAM 55. MS MARCO v2: MARS hybrid 1,884, MARS all-SSD 718, Chimera-CPU all-SSD 298, PLAID memory-mapped from SSD 38.}
\label{fig:large}
\end{figure}
 We test whether the gains from \system{} hold on the two largest corpora in PLAID's evaluation~\cite{santhanam2022plaid}, with Wikipedia (21.0\,M documents, 2.56\,B tokens) and MS~MARCO~v2 (138\,M documents, 7.93\,B tokens), whose indexes use 4,096 and 8,192 coarse clusters with 2.1\,M and 8.4\,M IVF leaves. With every tier on SSD, \system{} serves 670 and 718 queries per second with only 4.1 and 13.9\,GiB of DRAM (Figure~\ref{fig:large}). This is $1.9\times$ and $2.4\times$ the throughput of all-SSD \baseline{}, in line with the $1.7$--$3.1\times$ on the three smaller corpora (Table~\ref{tab:ladder}),
and $12\times$ and $19\times$ that of PLAID, which keeps its Wikipedia index in 324\,GiB of DRAM and memory-maps its MS~MARCO~v2 index from the same drives. The filtering tiers fit in DRAM on both corpora, but MS~MARCO~v2's 1.1\,TiB residual tier exceeds the server's 768\,GiB (Table~\ref{tab:index-size}). With them in DRAM, the hybrid raises throughput further to 2,193 and 1,884 queries per second, $3.3\times$ and $2.6\times$ all-SSD \system{}, with 112 and 340\,GiB of peak DRAM. On these corpora, reaching the same recall takes more work: each query token scans about three times as many IVF leaves as on MS~MARCO, and token-level filtering accounts for 76\% and 85\% of the extra query time, while reranking time barely grows. LEMUR is omitted in this evaluation because its FP32 vectors (1.2 and 3.7 TiB) exceed our DRAM.

\subsection{Index Size and Construction Cost}
\label{sec:eval-construction}

\begin{table}[t]
\centering
\small
\setlength{\tabcolsep}{0.8pt}
\begin{tabular*}{\columnwidth}{@{\extracolsep{\fill}}l rrrr rr@{}}
\toprule
& \multicolumn{4}{c}{Index size} & \multicolumn{2}{c}{Construction} \\
\cmidrule(lr){2-5}\cmidrule(l){6-7}
Corpus & Router & Filter & Rerank & Total & Time & Memory \\
\midrule
LoTTE & 0.13\,GiB & 12\,GiB & 36\,GiB & 49\,GiB & 179\,s & 16\,GiB \\
HotpotQA & 0.13\,GiB & 12\,GiB & 42\,GiB & 54\,GiB & 197\,s & 19\,GiB \\
MS MARCO & 0.13\,GiB & 25\,GiB & 85\,GiB & 110\,GiB & 380\,s & 36\,GiB \\
Wikipedia & 0.49\,GiB & 107\,GiB & 336\,GiB & 444\,GiB & 1,714\,s & 143\,GiB \\
MS MARCO v2 & 1.95\,GiB & 297\,GiB & 1.1\,TiB & 1.4\,TiB & 6,972\,s & 483\,GiB \\
\bottomrule
\end{tabular*}
\caption{On-disk index size and construction cost. }
\label{tab:index-size}
\end{table}
 Table~\ref{tab:index-size} shows the index size and construction cost across corpora. The index construction time and peak memory scale with corpus size. The filtering tiers take 21--25\% of each index and the router under 0.3\%. 
The filtering tiers set the DRAM cost of the hybrid, whereas all-SSD \system{} keeps only the router, metadata, and buffers in DRAM. 
Construction time from precomputed ColBERTv2 embeddings covers hierarchical k-means, RaBitQ encoding, similarity reordering, and writing to disk. Peak DRAM during construction stays about a third of the index size because \system{} streams the embeddings and keeps intermediate residuals on SSD.

 \section{Related Work}
\label{sec:related}
\textbf{Multi-vector engines.} \system{} targets fine-grained multi-vector retrieval on CPUs, including when the filtering index resides on SSD. Chimera and \system{} both use one-bit token codes for token- and document-level filtering~\cite{chen2026chimera}. Chimera accelerates these stages on a GPU. VecFlow-Chamfer~\cite{mo2026vecflowchamfer} runs multi-vector search on GPU superchips, and GIGP$^{+}$~\cite{bian2026gigpplus} splits it between the CPU and the GPU.
ESPN, STELLAR, and ColBERT-serve fetch reranking embeddings from disk~\cite{shrestha2023espn,guo2026stellar,huang2025colbertserve}. \system{} can also serve its filtering index from SSD, including the inverted lists scanned for token matches and the document records read to refine candidates (Table~\ref{tab:positioning}).

Other engines differ in what they search to find candidates. Some use token centroids~\cite{santhanam2022plaid,nardini2024emvb,bian2025igp,martinico2026tachiom} or score tokens in the probed lists~\cite{scheerer2025warp}. Others search a graph over documents~\cite{tian2026gem}, represent each document by a single vector~\cite{dhulipala2024muvera,jaasaari2026lemur}, or estimate token-set similarity with locality-sensitive hashing~\cite{engels2023dessert}. ConstBERT fixes the number of vectors per document~\cite{macavaney2025constant}, and FLINT pools both query and document vectors to a fixed budget~\cite{handa2026flint}. These models reduce the number of vectors produced by the encoder, while \system{} reduces the cost of searching those vectors.

\textbf{Token scoring.} Prior work maps vector comparisons to matrix products on GPUs~\cite{johnson2021faissgpu}, tensor cores~\cite{liu2024juno}, and Intel AMX~\cite{kim2025cabana,cho2026katoann}. For MaxSim, Flash-MaxSim and TileMaxSim retain each query token's best match as they score tiles of floating-point embeddings on GPUs~\cite{pony2026flashmaxsim,sharma2026tilemaxsim}. CPU scan kernels for product quantization and RaBitQ score compressed codes one query vector at a time~\cite{pq,andre2015fastscan,fastscan,gao2024rabitq,gao2024extendedrabitq}. \system{} unpacks a block of document codes once, reuses it across query tokens on AMX, and keeps per-token maxima.

\textbf{Document-score aggregation.} Section~\ref{sec:reduce} contrasts \system{} with WARP's sorted-list merge~\cite{scheerer2025warp} and dense document arrays~\cite{chen2026chimera}. Database aggregation and joins partition to keep updates local~\cite{boncz1999radix,polychroniou2014partitioning,muller2015aggregation}, though a global hash table can also be competitive~\cite{xue2025globalhash}; \system{} partitions during the IVF scan and fuses maxima and sums.

\textbf{SSD-resident vector search.} DiskANN, SPANN, and their successors serve single-vector indexes from SSD, keeping compressed vectors or centroids in DRAM~\cite{subramanya2019diskann,chen2021spann,xu2023spfresh,guo2025pipeann}. Starling stores nodes that are neighbors in its search graph in the same disk block~\cite{wang2024starling}; \system{} keeps even its filtering codes on SSD and places records by Chamfer similarity between documents, using a nearest-neighbor graph built only for placement (Section~\ref{sec:storage}).

\textbf{Selective precision and rerank depth.}
Prior work on database scans compares the most significant bits or bytes first and skips the rest when those alone determine the result~\cite{li2013bitweaving,feng2015byteslice}.
KatoANN computes full 16-bit distances on AMX only for codes that survive a high-byte pass~\cite{cho2026katoann}.
RaBitQ-SSD uses a bound derived from RaBitQ codes to avoid SSD reads on single-vector search~\cite{gao2024rabitq,xu2026rabitqssd}.
\system{}'s shared-winner model (Section~\ref{sec:shared-winner}) accounts for the covariance in MaxSim scoring when deciding which candidates need residuals and low-order bits.
 \section{Discussion and Future Work}
\label{sec:conclusion}
Fine-grained filtering reduces the documents fetched for reranking, but the CPU must first turn token matches into document scores. Partitioned document-score reduction and MaxSim scoring on matrix units cut that work, raising all-SSD throughput on LoTTE by 29\% at the same bytes read. Once the CPU was faster, the drives mattered more: across the three corpora at 0.99 Recall@100, similarity-based placement cut SSD requests by 23--39\%, and uncertainty-guided reranking cut residual bytes by 40--54\%, guided by shared-winner margins that stay close to their 99\% target where simpler error models miss or read 6--15\% more.

Against five state-of-the-art in-memory engines on three ColBERTv2 corpora at Recall@100 $\geq 0.95$, \system{} with its whole index on SSD achieved up to $7.9\times$ ($4.4\times$ on geometric mean) the throughput of the fastest engine while using $77$--$174\times$ less DRAM, with p99 latency below 100\,ms even at full load; its throughput grows $4.5$--$5.3\times$ from one to six SSDs, and settings tuned on past queries held on new ones. With its whole index in DRAM, it achieved up to $30\times$ ($20\times$), and with only its one-bit codes in DRAM, it retained 81\% of that throughput on geometric mean with 29\% of the memory on average. On two larger corpora, all-SSD \system{} held its speedup, achieving $12\times$ the throughput of in-memory PLAID on Wikipedia and $19\times$ that of disk-resident PLAID on MS~MARCO~v2.

\textbf{Limitations and future work.} First, \system orders its records offline. New documents can be appended out of order without changing results, but they cost extra reads until the records are reordered; whether to reorder online as documents arrive or periodically in batches remains open. Second, IVF search remains expensive on larger corpora, which need many more leaves per query token at the same recall (Section~\ref{sec:eval-large}); a token index that lowers this cost is a direction for future work. Third, our SSD measurements start from freshly written index files: under hours of continuous reads, the drives' bandwidth fell until the files were rewritten, so keeping a deployed on-disk index fast, for example by periodic background rewrites, remains future work. Finally, we calibrated the shared-winner error model only on ColBERTv2 text embeddings (54--110 tokens per document); whether it holds for visual document retrievers such as ColPali~\cite{faysse2025colpali}, with about a thousand patch embeddings per page, or STELLAR~\cite{guo2026stellar} remains open.

\begin{acks}
This work was partially supported by the NSF through awards IIS-2453461 and IIS-2615959 and CAREER award IIS-2541319, and by a Google DANI award.
We thank Xiao Yan and Qiang Yue for their valuable suggestions.
\end{acks}
\par
\begingroup
\interlinepenalty=10000
\bibliographystyle{ACM-Reference-Format}

\begin{thebibliography}{66}

\ifx \showCODEN    \undefined \def \showCODEN     #1{\unskip}     \fi
\ifx \showDOI      \undefined \def \showDOI       #1{#1}\fi
\ifx \showISBNx    \undefined \def \showISBNx     #1{\unskip}     \fi
\ifx \showISBNxiii \undefined \def \showISBNxiii  #1{\unskip}     \fi
\ifx \showISSN     \undefined \def \showISSN      #1{\unskip}     \fi
\ifx \showLCCN     \undefined \def \showLCCN      #1{\unskip}     \fi
\ifx \shownote     \undefined \def \shownote      #1{#1}          \fi
\ifx \showarticletitle \undefined \def \showarticletitle #1{#1}   \fi
\ifx \showURL      \undefined \def \showURL       {\relax}        \fi
\providecommand\bibfield[2]{#2}
\providecommand\bibinfo[2]{#2}
\providecommand\natexlab[1]{#1}
\providecommand\showeprint[2][]{arXiv:#2}

\bibitem[\protect\citeauthoryear{Andr{\'e}, Kermarrec, and
  Le~Scouarnec}{Andr{\'e} et~al\mbox{.}}{2015}]{andre2015fastscan}
\bibfield{author}{\bibinfo{person}{Fabien Andr{\'e}},
  \bibinfo{person}{Anne-Marie Kermarrec}, {and} \bibinfo{person}{Nicolas
  Le~Scouarnec}.} \bibinfo{year}{2015}\natexlab{}.
\newblock \showarticletitle{Cache Locality Is Not Enough: High-Performance
  Nearest Neighbor Search with Product Quantization Fast Scan}.
\newblock \bibinfo{journal}{\emph{Proceedings of the VLDB Endowment}}
  \bibinfo{volume}{9}, \bibinfo{number}{4} (\bibinfo{year}{2015}),
  \bibinfo{pages}{288--299}.
\newblock
\urldef\tempurl \url{https://doi.org/10.14778/2856318.2856324}
\showDOI{\tempurl}

\bibitem[\protect\citeauthoryear{Andr{\'e}, Kermarrec, and
  Le~Scouarnec}{Andr{\'e} et~al\mbox{.}}{2017}]{fastscan}
\bibfield{author}{\bibinfo{person}{Fabien Andr{\'e}},
  \bibinfo{person}{Anne-Marie Kermarrec}, {and} \bibinfo{person}{Nicolas
  Le~Scouarnec}.} \bibinfo{year}{2017}\natexlab{}.
\newblock \showarticletitle{Accelerated nearest neighbor search with {Quick
  ADC}}. In \bibinfo{booktitle}{\emph{Proceedings of the 2017 ACM on
  International Conference on Multimedia Retrieval}}.
  \bibinfo{publisher}{Association for Computing Machinery},
  \bibinfo{address}{New York, NY, USA}, \bibinfo{pages}{159--166}.
\newblock
\urldef\tempurl \url{https://doi.org/10.1145/3078971.3078992}
\showDOI{\tempurl}

\bibitem[\protect\citeauthoryear{Axboe}{Axboe}{2019}]{axboe2019iouring}
\bibfield{author}{\bibinfo{person}{Jens Axboe}.}
  \bibinfo{year}{2019}\natexlab{}.
\newblock \bibinfo{title}{Efficient {IO} with io\_uring}.
\newblock \bibinfo{howpublished}{\url{https://kernel.dk/io_uring.pdf}}.
\newblock

\bibitem[\protect\citeauthoryear{Bajaj, Campos, Craswell, Deng, Gao, Liu,
  Majumder, McNamara, Mitra, Nguyen, Rosenberg, Song, Stoica, Tiwary, and
  Wang}{Bajaj et~al\mbox{.}}{2016}]{bajaj2016msmarco}
\bibfield{author}{\bibinfo{person}{Payal Bajaj}, \bibinfo{person}{Daniel
  Campos}, \bibinfo{person}{Nick Craswell}, \bibinfo{person}{Li Deng},
  \bibinfo{person}{Jianfeng Gao}, \bibinfo{person}{Xiaodong Liu},
  \bibinfo{person}{Rangan Majumder}, \bibinfo{person}{Andrew McNamara},
  \bibinfo{person}{Bhaskar Mitra}, \bibinfo{person}{Tri Nguyen},
  \bibinfo{person}{Mir Rosenberg}, \bibinfo{person}{Xia Song},
  \bibinfo{person}{Alina Stoica}, \bibinfo{person}{Saurabh Tiwary}, {and}
  \bibinfo{person}{Tong Wang}.} \bibinfo{year}{2016}\natexlab{}.
\newblock \bibinfo{title}{{MS MARCO}: A Human Generated {MA}chine Reading
  {CO}mprehension Dataset}.
\newblock
\newblock
\showeprint[arxiv]{1611.09268}
\urldef\tempurl \url{https://arxiv.org/abs/1611.09268}
\showURL{\tempurl}

\bibitem[\protect\citeauthoryear{Bian, Yiu, and Tang}{Bian
  et~al\mbox{.}}{2025}]{bian2025igp}
\bibfield{author}{\bibinfo{person}{Zheng Bian}, \bibinfo{person}{Man~Lung Yiu},
  {and} \bibinfo{person}{Bo Tang}.} \bibinfo{year}{2025}\natexlab{}.
\newblock \showarticletitle{{IGP}: Efficient Multi-Vector Retrieval via
  Proximity Graph Index}. In \bibinfo{booktitle}{\emph{Proceedings of the 48th
  International ACM SIGIR Conference on Research and Development in Information
  Retrieval}}. \bibinfo{publisher}{Association for Computing Machinery},
  \bibinfo{address}{New York, NY, USA}, \bibinfo{pages}{2524--2533}.
\newblock
\urldef\tempurl \url{https://doi.org/10.1145/3726302.3730004}
\showDOI{\tempurl}

\bibitem[\protect\citeauthoryear{Bian, Yiu, and Tang}{Bian
  et~al\mbox{.}}{2026}]{bian2026gigpplus}
\bibfield{author}{\bibinfo{person}{Zheng Bian}, \bibinfo{person}{Man~Lung Yiu},
  {and} \bibinfo{person}{Bo Tang}.} \bibinfo{year}{2026}\natexlab{}.
\newblock \showarticletitle{{GIGP}$^{+}$: A {CPU-GPU} Co-Processing Engine for
  Multi-Vector Retrieval}. In \bibinfo{booktitle}{\emph{Proceedings of the 49th
  International ACM SIGIR Conference on Research and Development in Information
  Retrieval}}. \bibinfo{publisher}{Association for Computing Machinery},
  \bibinfo{address}{New York, NY, USA}, \bibinfo{pages}{88--98}.
\newblock
\urldef\tempurl \url{https://doi.org/10.1145/3805712.3809743}
\showDOI{\tempurl}

\bibitem[\protect\citeauthoryear{Boncz, Manegold, and Kersten}{Boncz
  et~al\mbox{.}}{1999}]{boncz1999radix}
\bibfield{author}{\bibinfo{person}{Peter~A. Boncz}, \bibinfo{person}{Stefan
  Manegold}, {and} \bibinfo{person}{Martin~L. Kersten}.}
  \bibinfo{year}{1999}\natexlab{}.
\newblock \showarticletitle{Database Architecture Optimized for the New
  Bottleneck: Memory Access}. In \bibinfo{booktitle}{\emph{Proceedings of the
  25th International Conference on Very Large Data Bases (VLDB)}}.
  \bibinfo{publisher}{Morgan Kaufmann Publishers Inc.}, \bibinfo{address}{San
  Francisco, CA, USA}, \bibinfo{pages}{54--65}.
\newblock

\bibitem[\protect\citeauthoryear{Chen, Zhao, Wang, Li, Liu, Li, Yang, and
  Wang}{Chen et~al\mbox{.}}{2021}]{chen2021spann}
\bibfield{author}{\bibinfo{person}{Qi Chen}, \bibinfo{person}{Bing Zhao},
  \bibinfo{person}{Haidong Wang}, \bibinfo{person}{Mingqin Li},
  \bibinfo{person}{Chuanjie Liu}, \bibinfo{person}{Zengzhong Li},
  \bibinfo{person}{Mao Yang}, {and} \bibinfo{person}{Jingdong Wang}.}
  \bibinfo{year}{2021}\natexlab{}.
\newblock \bibinfo{title}{{SPANN}: Highly-efficient Billion-scale Approximate
  Nearest Neighbor Search}.
\newblock
\newblock
\showeprint[arxiv]{2111.08566}
\urldef\tempurl \url{https://arxiv.org/abs/2111.08566}
\showURL{\tempurl}

\bibitem[\protect\citeauthoryear{Chen, Liu, Meliou, and Yan}{Chen
  et~al\mbox{.}}{2026}]{chen2026chimera}
\bibfield{author}{\bibinfo{person}{Yanqi Chen}, \bibinfo{person}{Juelin Liu},
  \bibinfo{person}{Alexandra Meliou}, {and} \bibinfo{person}{Xiao Yan}.}
  \bibinfo{year}{2026}\natexlab{}.
\newblock \bibinfo{title}{{Chimera}: Efficient Multi-Vector Retrieval via
  {GPU}--{CPU} Co-Processing}.
\newblock
\newblock
\showeprint[arxiv]{2608.23553}
\urldef\tempurl \url{https://arxiv.org/abs/2608.23553v2}
\showURL{\tempurl}

\bibitem[\protect\citeauthoryear{Cho and Kim}{Cho and Kim}{2026}]{cho2026katoann}
\bibfield{author}{\bibinfo{person}{Soobin Cho} {and} \bibinfo{person}{Gyuyeong
  Kim}.} \bibinfo{year}{2026}\natexlab{}.
\newblock \bibinfo{title}{{KatoANN}: Enabling Near-Exact Vector Search at the
  Speed of Lossy Scans with {CPU} Matrix Engines}.
\newblock
\newblock
\showeprint[arxiv]{2610.27508}
\urldef\tempurl \url{https://arxiv.org/abs/2610.27508}
\showURL{\tempurl}

\bibitem[\protect\citeauthoryear{Cohn, Gumaste, Hoang, and Lakshman}{Cohn
  et~al\mbox{.}}{2026}]{cohn2026protocol}
\bibfield{author}{\bibinfo{person}{Gabrielle Cohn}, \bibinfo{person}{Rohan
  Gumaste}, \bibinfo{person}{Minh Hoang}, {and} \bibinfo{person}{Vihan
  Lakshman}.} \bibinfo{year}{2026}\natexlab{}.
\newblock \bibinfo{title}{{ProtoCol}: Late Interaction Retrieval for Protein
  Homolog Search}.
\newblock
\newblock
\showeprint[arxiv]{2605.29158}
\urldef\tempurl \url{https://arxiv.org/abs/2605.29158}
\showURL{\tempurl}
\newblock
\shownote{ICML 2026 Workshop on Generative and Agentic AI for Biology.}

\bibitem[\protect\citeauthoryear{Dhulipala, Hadian, Jayaram, Lee, and
  Mirrokni}{Dhulipala et~al\mbox{.}}{2024}]{dhulipala2024muvera}
\bibfield{author}{\bibinfo{person}{Laxman Dhulipala}, \bibinfo{person}{Majid
  Hadian}, \bibinfo{person}{Rajesh Jayaram}, \bibinfo{person}{Jason Lee}, {and}
  \bibinfo{person}{Vahab Mirrokni}.} \bibinfo{year}{2024}\natexlab{}.
\newblock \bibinfo{title}{{MUVERA}: Multi-Vector Retrieval via Fixed
  Dimensional Encodings}.
\newblock
\newblock
\showeprint[arxiv]{2405.19504}
\urldef\tempurl \url{https://arxiv.org/abs/2405.19504}
\showURL{\tempurl}

\bibitem[\protect\citeauthoryear{Dhulipala, Kabiljo, Karrer, Ottaviano,
  Pupyrev, and Shalita}{Dhulipala et~al\mbox{.}}{2016}]{dhulipala2016bisection}
\bibfield{author}{\bibinfo{person}{Laxman Dhulipala}, \bibinfo{person}{Igor
  Kabiljo}, \bibinfo{person}{Brian Karrer}, \bibinfo{person}{Giuseppe
  Ottaviano}, \bibinfo{person}{Sergey Pupyrev}, {and} \bibinfo{person}{Alon
  Shalita}.} \bibinfo{year}{2016}\natexlab{}.
\newblock \showarticletitle{Compressing Graphs and Indexes with Recursive Graph
  Bisection}. In \bibinfo{booktitle}{\emph{Proceedings of the 22nd ACM SIGKDD
  International Conference on Knowledge Discovery and Data Mining}}.
  \bibinfo{publisher}{Association for Computing Machinery},
  \bibinfo{address}{New York, NY, USA}, \bibinfo{pages}{1535--1544}.
\newblock
\urldef\tempurl \url{https://doi.org/10.1145/2939672.2939862}
\showDOI{\tempurl}

\bibitem[\protect\citeauthoryear{Dong, Charikar, and Li}{Dong
  et~al\mbox{.}}{2011}]{dong2011nndescent}
\bibfield{author}{\bibinfo{person}{Wei Dong}, \bibinfo{person}{Moses Charikar},
  {and} \bibinfo{person}{Kai Li}.} \bibinfo{year}{2011}\natexlab{}.
\newblock \showarticletitle{Efficient K-Nearest Neighbor Graph Construction for
  Generic Similarity Measures}. In \bibinfo{booktitle}{\emph{Proceedings of the
  20th International Conference on World Wide Web (WWW)}}.
  \bibinfo{publisher}{Association for Computing Machinery},
  \bibinfo{address}{New York, NY, USA}, \bibinfo{pages}{577--586}.
\newblock
\urldef\tempurl \url{https://doi.org/10.1145/1963405.1963487}
\showDOI{\tempurl}

\bibitem[\protect\citeauthoryear{{Elastic}}{{Elastic}}{2025}]{elastic2025rankvectors}
\bibfield{author}{\bibinfo{person}{{Elastic}}.}
  \bibinfo{year}{2025}\natexlab{}.
\newblock \bibinfo{title}{Rank Vectors Field Type}.
\newblock
\newblock
\urldef\tempurl \url{https://www.elastic.co/docs/reference/elasticsearch/mapping-reference/rank-vectors}
\showURL{\tempurl}
\newblock
\shownote{Elasticsearch documentation; preview since 9.0; accessed 2026-11-01.}

\bibitem[\protect\citeauthoryear{Engels, Coleman, Lakshman, and
  Shrivastava}{Engels et~al\mbox{.}}{2023}]{engels2023dessert}
\bibfield{author}{\bibinfo{person}{Joshua Engels}, \bibinfo{person}{Benjamin
  Coleman}, \bibinfo{person}{Vihan Lakshman}, {and} \bibinfo{person}{Anshumali
  Shrivastava}.} \bibinfo{year}{2023}\natexlab{}.
\newblock \showarticletitle{{DESSERT}: An Efficient Algorithm for Vector Set
  Search with Vector Set Queries}. In \bibinfo{booktitle}{\emph{Advances in
  Neural Information Processing Systems}}, Vol.~\bibinfo{volume}{36}.
  \bibinfo{publisher}{Curran Associates, Inc.}, \bibinfo{address}{Red Hook, NY,
  USA}, \bibinfo{pages}{67972--67992}.
\newblock
\urldef\tempurl \url{https://doi.org/10.52202/075280-2974}
\showDOI{\tempurl}

\bibitem[\protect\citeauthoryear{Faysse, Sibille, Wu, Omrani, Viaud, Hudelot,
  and Colombo}{Faysse et~al\mbox{.}}{2025}]{faysse2025colpali}
\bibfield{author}{\bibinfo{person}{Manuel Faysse}, \bibinfo{person}{Hugues
  Sibille}, \bibinfo{person}{Tony Wu}, \bibinfo{person}{Bilel Omrani},
  \bibinfo{person}{Gautier Viaud}, \bibinfo{person}{C{\'e}line Hudelot}, {and}
  \bibinfo{person}{Pierre Colombo}.} \bibinfo{year}{2025}\natexlab{}.
\newblock \showarticletitle{{ColPali}: Efficient Document Retrieval with Vision
  Language Models}. In \bibinfo{booktitle}{\emph{Proceedings of the
  International Conference on Learning Representations (ICLR)}}.
  \bibinfo{publisher}{OpenReview.net}.
\newblock
\newblock
\shownote{arXiv:2407.01449.}

\bibitem[\protect\citeauthoryear{Feng, Lo, Kao, and Xu}{Feng
  et~al\mbox{.}}{2015}]{feng2015byteslice}
\bibfield{author}{\bibinfo{person}{Ziqiang Feng}, \bibinfo{person}{Eric Lo},
  \bibinfo{person}{Ben Kao}, {and} \bibinfo{person}{Wenjian Xu}.}
  \bibinfo{year}{2015}\natexlab{}.
\newblock \showarticletitle{{ByteSlice}: Pushing the Envelop of Main Memory
  Data Processing with a New Storage Layout}. In
  \bibinfo{booktitle}{\emph{Proceedings of the ACM SIGMOD International
  Conference on Management of Data}}. \bibinfo{publisher}{Association for
  Computing Machinery}, \bibinfo{address}{New York, NY, USA},
  \bibinfo{pages}{31--46}.
\newblock
\urldef\tempurl \url{https://doi.org/10.1145/2723372.2747642}
\showDOI{\tempurl}

\bibitem[\protect\citeauthoryear{Gao, Gou, Xu, Yang, Long, and Wong}{Gao
  et~al\mbox{.}}{2024}]{gao2024extendedrabitq}
\bibfield{author}{\bibinfo{person}{Jianyang Gao}, \bibinfo{person}{Yutong Gou},
  \bibinfo{person}{Yuexuan Xu}, \bibinfo{person}{Yongyi Yang},
  \bibinfo{person}{Cheng Long}, {and} \bibinfo{person}{Raymond Chi-Wing Wong}.}
  \bibinfo{year}{2024}\natexlab{}.
\newblock \bibinfo{title}{Practical and Asymptotically Optimal Quantization of
  High-Dimensional Vectors in Euclidean Space for Approximate Nearest Neighbor
  Search}.
\newblock
\newblock
\showeprint[arxiv]{2409.09913}
\urldef\tempurl \url{https://arxiv.org/abs/2409.09913}
\showURL{\tempurl}

\bibitem[\protect\citeauthoryear{Gao, Gou, Xu, Yang, Long, and Wong}{Gao
  et~al\mbox{.}}{2026}]{rabitq_library}
\bibfield{author}{\bibinfo{person}{Jianyang Gao}, \bibinfo{person}{Yutong Gou},
  \bibinfo{person}{Yuexuan Xu}, \bibinfo{person}{Yongyi Yang},
  \bibinfo{person}{Cheng Long}, {and} \bibinfo{person}{Raymond Chi-Wing Wong}.}
  \bibinfo{year}{2026}\natexlab{}.
\newblock \bibinfo{title}{{RaBitQ-Library}}.
\newblock
  \bibinfo{howpublished}{\url{https://github.com/VectorDB-NTU/RaBitQ-Library}}.
\newblock
\newblock
\shownote{GitHub repository.}

\bibitem[\protect\citeauthoryear{Gao and Long}{Gao and Long}{2024}]{gao2024rabitq}
\bibfield{author}{\bibinfo{person}{Jianyang Gao} {and} \bibinfo{person}{Cheng
  Long}.} \bibinfo{year}{2024}\natexlab{}.
\newblock \bibinfo{title}{{RaBitQ}: Quantizing High-Dimensional Vectors with a
  Theoretical Error Bound for Approximate Nearest Neighbor Search}.
\newblock
\newblock
\showeprint[arxiv]{2405.12497}
\urldef\tempurl \url{https://arxiv.org/abs/2405.12497}
\showURL{\tempurl}

\bibitem[\protect\citeauthoryear{Guo and Lu}{Guo and Lu}{2025}]{guo2025pipeann}
\bibfield{author}{\bibinfo{person}{Hao Guo} {and} \bibinfo{person}{Youyou Lu}.}
  \bibinfo{year}{2025}\natexlab{}.
\newblock \showarticletitle{Achieving Low-Latency Graph-Based Vector Search via
  Aligning Best-First Search Algorithm with {SSD}}. In
  \bibinfo{booktitle}{\emph{19th USENIX Symposium on Operating Systems Design
  and Implementation (OSDI 25)}}. \bibinfo{publisher}{USENIX Association},
  \bibinfo{address}{Boston, MA}, \bibinfo{pages}{171--186}.
\newblock
\urldef\tempurl \url{https://www.usenix.org/conference/osdi25/presentation/guo}
\showURL{\tempurl}

\bibitem[\protect\citeauthoryear{Guo, Hu, Mao, Liu, Ge, Zhang, Zhou, and
  Gao}{Guo et~al\mbox{.}}{2026}]{guo2026stellar}
\bibfield{author}{\bibinfo{person}{Yuxiang Guo}, \bibinfo{person}{Zhonghao Hu},
  \bibinfo{person}{Yuren Mao}, \bibinfo{person}{Yuhang Liu},
  \bibinfo{person}{Congcong Ge}, \bibinfo{person}{Xiaolu Zhang},
  \bibinfo{person}{Jun Zhou}, {and} \bibinfo{person}{Yunjun Gao}.}
  \bibinfo{year}{2026}\natexlab{}.
\newblock \bibinfo{title}{Stellar: Scalable Multimodal Document Retrieval for
  Natural Language Queries}.
\newblock
\newblock
\showeprint[arxiv]{2606.19960}
\urldef\tempurl \url{https://arxiv.org/abs/2606.19960}
\showURL{\tempurl}

\bibitem[\protect\citeauthoryear{Handa, Arabzadeh, and Zaharia}{Handa
  et~al\mbox{.}}{2026}]{handa2026flint}
\bibfield{author}{\bibinfo{person}{Himank Handa}, \bibinfo{person}{Negar
  Arabzadeh}, {and} \bibinfo{person}{Matei Zaharia}.}
  \bibinfo{year}{2026}\natexlab{}.
\newblock \bibinfo{title}{{FLINT}: Fixed-budget Late Interaction}.
\newblock
\newblock
\showeprint[arxiv]{2610.27273}
\urldef\tempurl \url{https://arxiv.org/abs/2610.27273}
\showURL{\tempurl}

\bibitem[\protect\citeauthoryear{Huang, Venkatesh, Dingankar, Mallia, Campos,
  Jiao, Potts, Zaharia, Boahen, Khattab, Sarup, and Santhanam}{Huang
  et~al\mbox{.}}{2025}]{huang2025colbertserve}
\bibfield{author}{\bibinfo{person}{Kaili Huang}, \bibinfo{person}{Thejas
  Venkatesh}, \bibinfo{person}{Uma Dingankar}, \bibinfo{person}{Antonio
  Mallia}, \bibinfo{person}{Daniel Campos}, \bibinfo{person}{Jian Jiao},
  \bibinfo{person}{Christopher Potts}, \bibinfo{person}{Matei Zaharia},
  \bibinfo{person}{Kwabena Boahen}, \bibinfo{person}{Omar Khattab},
  \bibinfo{person}{Saarthak Sarup}, {and} \bibinfo{person}{Keshav Santhanam}.}
  \bibinfo{year}{2025}\natexlab{}.
\newblock \showarticletitle{{ColBERT-Serve}: Efficient Multi-Stage
  Memory-Mapped Scoring}. In \bibinfo{booktitle}{\emph{Advances in Information
  Retrieval (ECIR)}} \emph{(\bibinfo{series}{Lecture Notes in Computer
  Science})}, Vol.~\bibinfo{volume}{15575}. \bibinfo{publisher}{Springer Nature
  Switzerland}, \bibinfo{address}{Cham, Switzerland}, \bibinfo{pages}{21--30}.
\newblock
\urldef\tempurl \url{https://doi.org/10.1007/978-3-031-88717-8_3}
\showDOI{\tempurl}

\bibitem[\protect\citeauthoryear{J{\"a}{\"a}saari, Hyv{\"o}nen, and
  Roos}{J{\"a}{\"a}saari et~al\mbox{.}}{2026}]{jaasaari2026lemur}
\bibfield{author}{\bibinfo{person}{Elias J{\"a}{\"a}saari},
  \bibinfo{person}{Ville Hyv{\"o}nen}, {and} \bibinfo{person}{Teemu Roos}.}
  \bibinfo{year}{2026}\natexlab{}.
\newblock \bibinfo{title}{{LEMUR}: Learned Multi-Vector Retrieval}.
\newblock
\newblock
\showeprint[arxiv]{2601.21853}
\urldef\tempurl \url{https://arxiv.org/abs/2601.21853}
\showURL{\tempurl}

\bibitem[\protect\citeauthoryear{J{\'e}gou, Douze, and Schmid}{J{\'e}gou
  et~al\mbox{.}}{2011}]{pq}
\bibfield{author}{\bibinfo{person}{Herv{\'e} J{\'e}gou},
  \bibinfo{person}{Matthijs Douze}, {and} \bibinfo{person}{Cordelia Schmid}.}
  \bibinfo{year}{2011}\natexlab{}.
\newblock \showarticletitle{Product quantization for nearest neighbor search}.
\newblock \bibinfo{journal}{\emph{IEEE transactions on pattern analysis and
  machine intelligence}} \bibinfo{volume}{33}, \bibinfo{number}{1}
  (\bibinfo{year}{2011}), \bibinfo{pages}{117--128}.
\newblock

\bibitem[\protect\citeauthoryear{Johnson, Douze, and J{\'e}gou}{Johnson
  et~al\mbox{.}}{2021}]{johnson2021faissgpu}
\bibfield{author}{\bibinfo{person}{Jeff Johnson}, \bibinfo{person}{Matthijs
  Douze}, {and} \bibinfo{person}{Herv{\'e} J{\'e}gou}.}
  \bibinfo{year}{2021}\natexlab{}.
\newblock \showarticletitle{Billion-Scale Similarity Search with {GPUs}}.
\newblock \bibinfo{journal}{\emph{IEEE Transactions on Big Data}}
  \bibinfo{volume}{7}, \bibinfo{number}{3} (\bibinfo{year}{2021}),
  \bibinfo{pages}{535--547}.
\newblock

\bibitem[\protect\citeauthoryear{Karpukhin, Oguz, Min, Lewis, Wu, Edunov, Chen,
  and Yih}{Karpukhin et~al\mbox{.}}{2020}]{karpukhin2020dpr}
\bibfield{author}{\bibinfo{person}{Vladimir Karpukhin}, \bibinfo{person}{Barlas
  Oguz}, \bibinfo{person}{Sewon Min}, \bibinfo{person}{Patrick Lewis},
  \bibinfo{person}{Ledell Wu}, \bibinfo{person}{Sergey Edunov},
  \bibinfo{person}{Danqi Chen}, {and} \bibinfo{person}{Wen-tau Yih}.}
  \bibinfo{year}{2020}\natexlab{}.
\newblock \showarticletitle{Dense Passage Retrieval for Open-Domain Question
  Answering}. In \bibinfo{booktitle}{\emph{Proceedings of the 2020 Conference
  on Empirical Methods in Natural Language Processing (EMNLP)}}.
  \bibinfo{publisher}{Association for Computational Linguistics},
  \bibinfo{address}{Online}, \bibinfo{pages}{6769--6781}.
\newblock
\urldef\tempurl \url{https://doi.org/10.18653/v1/2020.emnlp-main.550}
\showDOI{\tempurl}

\bibitem[\protect\citeauthoryear{Khattab and Zaharia}{Khattab and
  Zaharia}{2020}]{khattab2020colbert}
\bibfield{author}{\bibinfo{person}{Omar Khattab} {and} \bibinfo{person}{Matei
  Zaharia}.} \bibinfo{year}{2020}\natexlab{}.
\newblock \bibinfo{title}{{ColBERT}: Efficient and Effective Passage Search via
  Contextualized Late Interaction over {BERT}}.
\newblock
\newblock
\showeprint[arxiv]{2004.12832}
\urldef\tempurl \url{https://arxiv.org/abs/2004.12832}
\showURL{\tempurl}

\bibitem[\protect\citeauthoryear{Kim, Ji, Kang, Lee, Kim, and Kim}{Kim
  et~al\mbox{.}}{2025}]{kim2025cabana}
\bibfield{author}{\bibinfo{person}{Minho Kim}, \bibinfo{person}{Houxiang Ji},
  \bibinfo{person}{Jaeyoung Kang}, \bibinfo{person}{Hwanjun Lee},
  \bibinfo{person}{Daehoon Kim}, {and} \bibinfo{person}{Nam~Sung Kim}.}
  \bibinfo{year}{2025}\natexlab{}.
\newblock \showarticletitle{{CABANA}: Cluster-Aware Query Batching for
  Accelerating Billion-Scale {ANNS} with {Intel} {AMX}}.
\newblock \bibinfo{journal}{\emph{IEEE Computer Architecture Letters}}
  \bibinfo{volume}{24}, \bibinfo{number}{2} (\bibinfo{year}{2025}),
  \bibinfo{pages}{289--292}.
\newblock
\urldef\tempurl \url{https://doi.org/10.1109/LCA.2025.3596970}
\showDOI{\tempurl}

\bibitem[\protect\citeauthoryear{Kordopatis-Zilos, Papadopoulos, Patras, and
  Kompatsiaris}{Kordopatis-Zilos et~al\mbox{.}}{2019}]{kordopatis2019visil}
\bibfield{author}{\bibinfo{person}{Giorgos Kordopatis-Zilos},
  \bibinfo{person}{Symeon Papadopoulos}, \bibinfo{person}{Ioannis Patras},
  {and} \bibinfo{person}{Ioannis Kompatsiaris}.}
  \bibinfo{year}{2019}\natexlab{}.
\newblock \showarticletitle{{ViSiL}: Fine-Grained Spatio-Temporal Video
  Similarity Learning}. In \bibinfo{booktitle}{\emph{Proceedings of the
  IEEE/CVF International Conference on Computer Vision (ICCV)}}.
  \bibinfo{publisher}{IEEE}, \bibinfo{address}{Piscataway, NJ, USA},
  \bibinfo{pages}{6351--6360}.
\newblock

\bibitem[\protect\citeauthoryear{Lee, Dai, Duddu, Lei, Naim, Chang, and
  Zhao}{Lee et~al\mbox{.}}{2023}]{lee2023xtr}
\bibfield{author}{\bibinfo{person}{Jinhyuk Lee}, \bibinfo{person}{Zhuyun Dai},
  \bibinfo{person}{Sai Meher~Karthik Duddu}, \bibinfo{person}{Tao Lei},
  \bibinfo{person}{Iftekhar Naim}, \bibinfo{person}{Ming-Wei Chang}, {and}
  \bibinfo{person}{Vincent Zhao}.} \bibinfo{year}{2023}\natexlab{}.
\newblock \showarticletitle{Rethinking the Role of Token Retrieval in
  Multi-Vector Retrieval}. In \bibinfo{booktitle}{\emph{Advances in Neural
  Information Processing Systems}}, Vol.~\bibinfo{volume}{36}.
  \bibinfo{publisher}{Curran Associates, Inc.}, \bibinfo{address}{Red Hook, NY,
  USA}, \bibinfo{pages}{15384--15405}.
\newblock
\urldef\tempurl \url{https://doi.org/10.52202/075280-0677}
\showDOI{\tempurl}

\bibitem[\protect\citeauthoryear{Li, Liu, Wu, Xu, Zhao, Huang, Kang, Chen, Li,
  and Lee}{Li et~al\mbox{.}}{2019}]{mind}
\bibfield{author}{\bibinfo{person}{Chao Li}, \bibinfo{person}{Zhiyuan Liu},
  \bibinfo{person}{Mengmeng Wu}, \bibinfo{person}{Yuchi Xu},
  \bibinfo{person}{Huan Zhao}, \bibinfo{person}{Pipei Huang},
  \bibinfo{person}{Guoliang Kang}, \bibinfo{person}{Qiwei Chen},
  \bibinfo{person}{Wei Li}, {and} \bibinfo{person}{Dik~Lun Lee}.}
  \bibinfo{year}{2019}\natexlab{}.
\newblock \showarticletitle{Multi-interest network with dynamic routing for
  recommendation at Tmall}. In \bibinfo{booktitle}{\emph{Proceedings of the
  28th ACM international conference on information and knowledge management}}.
  \bibinfo{pages}{2615--2623}.
\newblock

\bibitem[\protect\citeauthoryear{Li and Patel}{Li and Patel}{2013}]{li2013bitweaving}
\bibfield{author}{\bibinfo{person}{Yinan Li} {and} \bibinfo{person}{Jignesh~M.
  Patel}.} \bibinfo{year}{2013}\natexlab{}.
\newblock \showarticletitle{{BitWeaving}: Fast Scans for Main Memory Data
  Processing}. In \bibinfo{booktitle}{\emph{Proceedings of the ACM SIGMOD
  International Conference on Management of Data}}.
  \bibinfo{publisher}{Association for Computing Machinery},
  \bibinfo{address}{New York, NY, USA}, \bibinfo{pages}{289--300}.
\newblock
\urldef\tempurl \url{https://doi.org/10.1145/2463676.2465322}
\showDOI{\tempurl}

\bibitem[\protect\citeauthoryear{Liu, Ni, Leng, Feng, Guo, Chen, Li, Guo, and
  Zhu}{Liu et~al\mbox{.}}{2024}]{liu2024juno}
\bibfield{author}{\bibinfo{person}{Zihan Liu}, \bibinfo{person}{Wentao Ni},
  \bibinfo{person}{Jingwen Leng}, \bibinfo{person}{Yu Feng},
  \bibinfo{person}{Cong Guo}, \bibinfo{person}{Quan Chen},
  \bibinfo{person}{Chao Li}, \bibinfo{person}{Minyi Guo}, {and}
  \bibinfo{person}{Yuhao Zhu}.} \bibinfo{year}{2024}\natexlab{}.
\newblock \showarticletitle{{JUNO}: Optimizing High-Dimensional Approximate
  Nearest Neighbour Search with Sparsity-Aware Algorithm and Ray-Tracing Core
  Mapping}. In \bibinfo{booktitle}{\emph{Proceedings of the 29th ACM
  International Conference on Architectural Support for Programming Languages
  and Operating Systems, Volume 2 (ASPLOS)}}. \bibinfo{publisher}{Association
  for Computing Machinery}, \bibinfo{address}{New York, NY, USA},
  \bibinfo{pages}{549--565}.
\newblock
\urldef\tempurl \url{https://doi.org/10.1145/3620665.3640360}
\showDOI{\tempurl}

\bibitem[\protect\citeauthoryear{Ma, Wang, Yang, Wei, and Lin}{Ma
  et~al\mbox{.}}{2024}]{ma2024repllama}
\bibfield{author}{\bibinfo{person}{Xueguang Ma}, \bibinfo{person}{Liang Wang},
  \bibinfo{person}{Nan Yang}, \bibinfo{person}{Furu Wei}, {and}
  \bibinfo{person}{Jimmy Lin}.} \bibinfo{year}{2024}\natexlab{}.
\newblock \showarticletitle{Fine-Tuning {LLaMA} for Multi-Stage Text
  Retrieval}. In \bibinfo{booktitle}{\emph{Proceedings of the 47th
  International ACM SIGIR Conference on Research and Development in Information
  Retrieval}}. \bibinfo{publisher}{Association for Computing Machinery},
  \bibinfo{address}{New York, NY, USA}, \bibinfo{pages}{2421--2425}.
\newblock
\urldef\tempurl \url{https://doi.org/10.1145/3626772.3657951}
\showDOI{\tempurl}

\bibitem[\protect\citeauthoryear{MacAvaney, Mallia, and Tonellotto}{MacAvaney
  et~al\mbox{.}}{2025}]{macavaney2025constant}
\bibfield{author}{\bibinfo{person}{Sean MacAvaney}, \bibinfo{person}{Antonio
  Mallia}, {and} \bibinfo{person}{Nicola Tonellotto}.}
  \bibinfo{year}{2025}\natexlab{}.
\newblock \bibinfo{title}{Efficient Constant-Space Multi-Vector Retrieval}.
\newblock
\newblock
\showeprint[arxiv]{2504.01818}
\urldef\tempurl \url{https://arxiv.org/abs/2504.01818}
\showURL{\tempurl}

\bibitem[\protect\citeauthoryear{Martinico, Nardini, Rulli, and
  Venturini}{Martinico et~al\mbox{.}}{2026}]{martinico2026tachiom}
\bibfield{author}{\bibinfo{person}{Silvio Martinico},
  \bibinfo{person}{Franco~Maria Nardini}, \bibinfo{person}{Cosimo Rulli}, {and}
  \bibinfo{person}{Rossano Venturini}.} \bibinfo{year}{2026}\natexlab{}.
\newblock \showarticletitle{Efficient Multivector Retrieval with Token-Aware
  Clustering and Hierarchical Indexing}. In
  \bibinfo{booktitle}{\emph{Proceedings of the 49th International ACM SIGIR
  Conference on Research and Development in Information Retrieval (SIGIR)}}.
  \bibinfo{publisher}{Association for Computing Machinery},
  \bibinfo{address}{New York, NY, USA}, \bibinfo{pages}{3982--3987}.
\newblock
\urldef\tempurl \url{https://doi.org/10.1145/3805712.3809927}
\showDOI{\tempurl}

\bibitem[\protect\citeauthoryear{Mo, Karsin, Adams, and Zhang}{Mo
  et~al\mbox{.}}{2026}]{mo2026vecflowchamfer}
\bibfield{author}{\bibinfo{person}{Chenghao Mo}, \bibinfo{person}{Ben Karsin},
  \bibinfo{person}{Philip Adams}, {and} \bibinfo{person}{Minjia Zhang}.}
  \bibinfo{year}{2026}\natexlab{}.
\newblock \showarticletitle{{VecFlow-Chamfer}: A {GPU}-based Data Management
  System for High-Performance Multi-Vector Search on Superchips}.
\newblock \bibinfo{journal}{\emph{Proceedings of the ACM on Management of
  Data}} \bibinfo{volume}{4}, \bibinfo{number}{1}, Article
  \bibinfo{articleno}{92} (\bibinfo{year}{2026}).
\newblock
\urldef\tempurl \url{https://doi.org/10.1145/3786706}
\showDOI{\tempurl}

\bibitem[\protect\citeauthoryear{M{\"u}ller, Sanders, Lacurie, Lehner, and
  F{\"a}rber}{M{\"u}ller et~al\mbox{.}}{2015}]{muller2015aggregation}
\bibfield{author}{\bibinfo{person}{Ingo M{\"u}ller}, \bibinfo{person}{Peter
  Sanders}, \bibinfo{person}{Arnaud Lacurie}, \bibinfo{person}{Wolfgang
  Lehner}, {and} \bibinfo{person}{Franz F{\"a}rber}.}
  \bibinfo{year}{2015}\natexlab{}.
\newblock \showarticletitle{Cache-Efficient Aggregation: Hashing Is Sorting}.
  In \bibinfo{booktitle}{\emph{Proceedings of the 2015 ACM SIGMOD International
  Conference on Management of Data}}. \bibinfo{publisher}{Association for
  Computing Machinery}, \bibinfo{address}{New York, NY, USA},
  \bibinfo{pages}{1123--1136}.
\newblock
\urldef\tempurl \url{https://doi.org/10.1145/2723372.2747644}
\showDOI{\tempurl}

\bibitem[\protect\citeauthoryear{Nardini, Rulli, and Venturini}{Nardini
  et~al\mbox{.}}{2024}]{nardini2024emvb}
\bibfield{author}{\bibinfo{person}{Franco~Maria Nardini},
  \bibinfo{person}{Cosimo Rulli}, {and} \bibinfo{person}{Rossano Venturini}.}
  \bibinfo{year}{2024}\natexlab{}.
\newblock \bibinfo{title}{Efficient Multi-Vector Dense Retrieval Using Bit
  Vectors}.
\newblock
\newblock
\showeprint[arxiv]{2404.02805}
\urldef\tempurl \url{https://arxiv.org/abs/2404.02805}
\showURL{\tempurl}

\bibitem[\protect\citeauthoryear{Polychroniou and Ross}{Polychroniou and
  Ross}{2014}]{polychroniou2014partitioning}
\bibfield{author}{\bibinfo{person}{Orestis Polychroniou} {and}
  \bibinfo{person}{Kenneth~A. Ross}.} \bibinfo{year}{2014}\natexlab{}.
\newblock \showarticletitle{A Comprehensive Study of Main-Memory Partitioning
  and Its Application to Large-Scale Comparison- and Radix-Sort}. In
  \bibinfo{booktitle}{\emph{Proceedings of the 2014 ACM SIGMOD International
  Conference on Management of Data}}. \bibinfo{publisher}{Association for
  Computing Machinery}, \bibinfo{address}{New York, NY, USA},
  \bibinfo{pages}{755--766}.
\newblock
\urldef\tempurl \url{https://doi.org/10.1145/2588555.2610522}
\showDOI{\tempurl}

\bibitem[\protect\citeauthoryear{Pony, Ezer, Goldfarb, Friedman, Naparstek, and
  Barzelay}{Pony et~al\mbox{.}}{2026}]{pony2026flashmaxsim}
\bibfield{author}{\bibinfo{person}{Roi Pony}, \bibinfo{person}{Daniel Ezer},
  \bibinfo{person}{Adi~Raz Goldfarb}, \bibinfo{person}{Idan Friedman},
  \bibinfo{person}{Oshri Naparstek}, {and} \bibinfo{person}{Udi Barzelay}.}
  \bibinfo{year}{2026}\natexlab{}.
\newblock \bibinfo{title}{{FLASH-MAXSIM}: {IO}-Aware Fused Kernels for
  Late-Interaction Retrieval}.
\newblock
\newblock
\showeprint[arxiv]{2605.29517}
\urldef\tempurl \url{https://arxiv.org/abs/2605.29517}
\showURL{\tempurl}

\bibitem[\protect\citeauthoryear{{Qdrant}}{{Qdrant}}{2024}]{qdrant2024multivector}
\bibfield{author}{\bibinfo{person}{{Qdrant}}.} \bibinfo{year}{2024}\natexlab{}.
\newblock \bibinfo{title}{Multivector Representations for Reranking in
  {Qdrant}}.
\newblock
\newblock
\urldef\tempurl \url{https://qdrant.tech/documentation/tutorials-search-engineering/using-multivector-representations/}
\showURL{\tempurl}
\newblock
\shownote{Qdrant documentation; accessed 2026-11-01.}

\bibitem[\protect\citeauthoryear{{Qdrant}}{{Qdrant}}{2026}]{qdrant2026pubmedmv}
\bibfield{author}{\bibinfo{person}{{Qdrant}}.} \bibinfo{year}{2026}\natexlab{}.
\newblock \bibinfo{title}{{PubMed-MV}}.
\newblock \bibinfo{howpublished}{Hugging Face Datasets}.
\newblock
\urldef\tempurl \url{https://huggingface.co/datasets/Qdrant/PubMed-MV}
\showURL{\tempurl}

\bibitem[\protect\citeauthoryear{Reddy, Martin, Yang, Yates, Sanders, Murray,
  Kriz, de~Melo, Van~Durme, and Chellappa}{Reddy et~al\mbox{.}}{2025}]{reddy2025videocolbert}
\bibfield{author}{\bibinfo{person}{Arun Reddy}, \bibinfo{person}{Alexander
  Martin}, \bibinfo{person}{Eugene Yang}, \bibinfo{person}{Andrew Yates},
  \bibinfo{person}{Kate Sanders}, \bibinfo{person}{Kenton Murray},
  \bibinfo{person}{Reno Kriz}, \bibinfo{person}{Celso~M. de Melo},
  \bibinfo{person}{Benjamin Van~Durme}, {and} \bibinfo{person}{Rama
  Chellappa}.} \bibinfo{year}{2025}\natexlab{}.
\newblock \showarticletitle{{Video-ColBERT}: Contextualized Late Interaction
  for Text-to-Video Retrieval}. In \bibinfo{booktitle}{\emph{Proceedings of the
  IEEE/CVF Conference on Computer Vision and Pattern Recognition (CVPR)}}.
  \bibinfo{publisher}{IEEE}, \bibinfo{address}{Piscataway, NJ, USA},
  \bibinfo{pages}{19691--19701}.
\newblock
\urldef\tempurl \url{https://doi.org/10.1109/CVPR52734.2025.01834}
\showDOI{\tempurl}

\bibitem[\protect\citeauthoryear{Santhanam, Khattab, Potts, and
  Zaharia}{Santhanam et~al\mbox{.}}{2022a}]{santhanam2022plaid}
\bibfield{author}{\bibinfo{person}{Keshav Santhanam}, \bibinfo{person}{Omar
  Khattab}, \bibinfo{person}{Christopher Potts}, {and} \bibinfo{person}{Matei
  Zaharia}.} \bibinfo{year}{2022}\natexlab{a}.
\newblock \bibinfo{title}{{PLAID}: An Efficient Engine for Late Interaction
  Retrieval}.
\newblock
\newblock
\showeprint[arxiv]{2205.09707}
\urldef\tempurl \url{https://arxiv.org/abs/2205.09707}
\showURL{\tempurl}

\bibitem[\protect\citeauthoryear{Santhanam, Khattab, Saad-Falcon, Potts, and
  Zaharia}{Santhanam et~al\mbox{.}}{2022b}]{santhanam2022colbertv2}
\bibfield{author}{\bibinfo{person}{Keshav Santhanam}, \bibinfo{person}{Omar
  Khattab}, \bibinfo{person}{Jon Saad-Falcon}, \bibinfo{person}{Christopher
  Potts}, {and} \bibinfo{person}{Matei Zaharia}.}
  \bibinfo{year}{2022}\natexlab{b}.
\newblock \showarticletitle{{ColBERTv2}: Effective and Efficient Retrieval via
  Lightweight Late Interaction}. In \bibinfo{booktitle}{\emph{Proceedings of
  the 2022 Conference of the North American Chapter of the Association for
  Computational Linguistics: Human Language Technologies}}.
  \bibinfo{publisher}{Association for Computational Linguistics},
  \bibinfo{address}{Seattle, United States}, \bibinfo{pages}{3715--3734}.
\newblock
\urldef\tempurl \url{https://doi.org/10.18653/v1/2022.naacl-main.272}
\showDOI{\tempurl}

\bibitem[\protect\citeauthoryear{Scheerer, Zaharia, Potts, Alonso, and
  Khattab}{Scheerer et~al\mbox{.}}{2025}]{scheerer2025warp}
\bibfield{author}{\bibinfo{person}{Jan~Luca Scheerer}, \bibinfo{person}{Matei
  Zaharia}, \bibinfo{person}{Christopher Potts}, \bibinfo{person}{Gustavo
  Alonso}, {and} \bibinfo{person}{Omar Khattab}.}
  \bibinfo{year}{2025}\natexlab{}.
\newblock \bibinfo{title}{{WARP}: An Efficient Engine for Multi-Vector
  Retrieval}.
\newblock
\newblock
\showeprint[arxiv]{2501.17788}
\urldef\tempurl \url{https://arxiv.org/abs/2501.17788}
\showURL{\tempurl}

\bibitem[\protect\citeauthoryear{Sharma}{Sharma}{2026}]{sharma2026tilemaxsim}
\bibfield{author}{\bibinfo{person}{Ashutosh Sharma}.}
  \bibinfo{year}{2026}\natexlab{}.
\newblock \bibinfo{title}{{TileMaxSim}: {IO}-Aware {GPU} {MaxSim} Scoring with
  Dimension Tiling and Fused Product Quantization}.
\newblock
\newblock
\showeprint[arxiv]{2606.26439}
\urldef\tempurl \url{https://arxiv.org/abs/2606.26439}
\showURL{\tempurl}

\bibitem[\protect\citeauthoryear{Shieh, Chen, Shann, and Chung}{Shieh
  et~al\mbox{.}}{2003}]{shieh2003docid}
\bibfield{author}{\bibinfo{person}{Wann-Yun Shieh}, \bibinfo{person}{Tien-Fu
  Chen}, \bibinfo{person}{Jean Jyh-Jiun Shann}, {and}
  \bibinfo{person}{Chung-Ping Chung}.} \bibinfo{year}{2003}\natexlab{}.
\newblock \showarticletitle{Inverted File Compression through Document
  Identifier Reassignment}.
\newblock \bibinfo{journal}{\emph{Information Processing \& Management}}
  \bibinfo{volume}{39}, \bibinfo{number}{1} (\bibinfo{year}{2003}),
  \bibinfo{pages}{117--131}.
\newblock
\urldef\tempurl \url{https://doi.org/10.1016/S0306-4573(02)00020-1}
\showDOI{\tempurl}

\bibitem[\protect\citeauthoryear{Shrestha, Reddy, and Li}{Shrestha
  et~al\mbox{.}}{2023}]{shrestha2023espn}
\bibfield{author}{\bibinfo{person}{Susav Shrestha}, \bibinfo{person}{Narasimha
  Reddy}, {and} \bibinfo{person}{Zongwang Li}.}
  \bibinfo{year}{2023}\natexlab{}.
\newblock \bibinfo{title}{{ESPN}: Memory-Efficient Multi-Vector Information
  Retrieval}.
\newblock
\newblock
\showeprint[arxiv]{2312.05417}
\urldef\tempurl \url{https://arxiv.org/abs/2312.05417}
\showURL{\tempurl}

\bibitem[\protect\citeauthoryear{Subramanya, Devvrit, Simhadri, Krishnawamy,
  and Kadekodi}{Subramanya et~al\mbox{.}}{2019}]{subramanya2019diskann}
\bibfield{author}{\bibinfo{person}{Suhas~Jayaram Subramanya},
  \bibinfo{person}{Fnu Devvrit}, \bibinfo{person}{Harsha~Vardhan Simhadri},
  \bibinfo{person}{Ravishankar Krishnawamy}, {and} \bibinfo{person}{Rohan
  Kadekodi}.} \bibinfo{year}{2019}\natexlab{}.
\newblock \showarticletitle{{DiskANN}: Fast Accurate Billion-point Nearest
  Neighbor Search on a Single Node}. In \bibinfo{booktitle}{\emph{Advances in
  Neural Information Processing Systems}}, Vol.~\bibinfo{volume}{32}.
  \bibinfo{publisher}{Curran Associates, Inc.}, \bibinfo{address}{Red Hook, NY,
  USA}, \bibinfo{pages}{13748--13758}.
\newblock
\urldef\tempurl \url{https://proceedings.nips.cc/paper_files/paper/2019/hash/09853c7fb1d3f8ee67a61b6bf4a7f8e6-Abstract.html}
\showURL{\tempurl}

\bibitem[\protect\citeauthoryear{Thakur, Reimers, R{\"u}ckl{\'e}, Srivastava,
  and Gurevych}{Thakur et~al\mbox{.}}{2021}]{thakur2021beir}
\bibfield{author}{\bibinfo{person}{Nandan Thakur}, \bibinfo{person}{Nils
  Reimers}, \bibinfo{person}{Andreas R{\"u}ckl{\'e}}, \bibinfo{person}{Abhishek
  Srivastava}, {and} \bibinfo{person}{Iryna Gurevych}.}
  \bibinfo{year}{2021}\natexlab{}.
\newblock \showarticletitle{{BEIR}: A Heterogeneous Benchmark for Zero-shot
  Evaluation of Information Retrieval Models}. In
  \bibinfo{booktitle}{\emph{Proceedings of the Neural Information Processing
  Systems Track on Datasets and Benchmarks}}, Vol.~\bibinfo{volume}{1}.
  \bibinfo{publisher}{Curran Associates, Inc.}, \bibinfo{address}{Red Hook, NY,
  USA}, \bibinfo{pages}{1--16}.
\newblock
\urldef\tempurl \url{https://datasets-benchmarks-proceedings.neurips.cc/paper/2021/hash/65b9eea6e1cc6bb9f0cd2a47751a186f-Abstract-round2.html}
\showURL{\tempurl}

\bibitem[\protect\citeauthoryear{Tian, Tian, Zhao, Zhang, and Zhou}{Tian
  et~al\mbox{.}}{2026}]{tian2026gem}
\bibfield{author}{\bibinfo{person}{Yao Tian}, \bibinfo{person}{Zhoujin Tian},
  \bibinfo{person}{Xi Zhao}, \bibinfo{person}{Ruiyuan Zhang}, {and}
  \bibinfo{person}{Xiaofang Zhou}.} \bibinfo{year}{2026}\natexlab{}.
\newblock \bibinfo{title}{{GEM}: A Native Graph-based Index for Multi-Vector
  Retrieval}.
\newblock
\newblock
\showeprint[arxiv]{2603.20336}
\urldef\tempurl \url{https://arxiv.org/abs/2603.20336}
\showURL{\tempurl}

\bibitem[\protect\citeauthoryear{Tsangaris and Naughton}{Tsangaris and
  Naughton}{1991}]{tsangaris1991clustering}
\bibfield{author}{\bibinfo{person}{Manolis~M. Tsangaris} {and}
  \bibinfo{person}{Jeffrey~F. Naughton}.} \bibinfo{year}{1991}\natexlab{}.
\newblock \showarticletitle{A Stochastic Approach for Clustering in Object
  Bases}. In \bibinfo{booktitle}{\emph{Proceedings of the ACM SIGMOD
  International Conference on Management of Data}}.
  \bibinfo{publisher}{Association for Computing Machinery},
  \bibinfo{address}{New York, NY, USA}, \bibinfo{pages}{12--21}.
\newblock
\urldef\tempurl \url{https://doi.org/10.1145/115790.115792}
\showDOI{\tempurl}

\bibitem[\protect\citeauthoryear{Villarreal}{Villarreal}{2024}]{villarreal2024amx}
\bibfield{author}{\bibinfo{person}{Alberto Villarreal}.}
  \bibinfo{year}{2024}\natexlab{}.
\newblock \bibinfo{title}{Code Sample: {Intel} Advanced Matrix Extensions
  ({Intel AMX})---Intrinsics Functions}.
\newblock
\newblock
\urldef\tempurl \url{https://www.intel.com/content/www/us/en/developer/articles/code-sample/advanced-matrix-extensions-intrinsics-functions.html}
\showURL{\tempurl}
\newblock
\shownote{Intel developer documentation; accessed 2026-10-16.}

\bibitem[\protect\citeauthoryear{Wang, Yang, Huang, Yang, Majumder, and
  Wei}{Wang et~al\mbox{.}}{2024b}]{wang2024e5mistral}
\bibfield{author}{\bibinfo{person}{Liang Wang}, \bibinfo{person}{Nan Yang},
  \bibinfo{person}{Xiaolong Huang}, \bibinfo{person}{Linjun Yang},
  \bibinfo{person}{Rangan Majumder}, {and} \bibinfo{person}{Furu Wei}.}
  \bibinfo{year}{2024}\natexlab{b}.
\newblock \showarticletitle{Improving Text Embeddings with Large Language
  Models}. In \bibinfo{booktitle}{\emph{Proceedings of the 62nd Annual Meeting
  of the Association for Computational Linguistics (Volume 1: Long Papers)}}.
  \bibinfo{publisher}{Association for Computational Linguistics},
  \bibinfo{address}{Bangkok, Thailand}, \bibinfo{pages}{11897--11916}.
\newblock
\urldef\tempurl \url{https://doi.org/10.18653/v1/2024.acl-long.642}
\showDOI{\tempurl}

\bibitem[\protect\citeauthoryear{Wang, Xu, Yi, Wu, Peng, Ke, Gao, Xu, Guo, and
  Xie}{Wang et~al\mbox{.}}{2024a}]{wang2024starling}
\bibfield{author}{\bibinfo{person}{Mengzhao Wang}, \bibinfo{person}{Weizhi Xu},
  \bibinfo{person}{Xiaomeng Yi}, \bibinfo{person}{Songlin Wu},
  \bibinfo{person}{Zhangyang Peng}, \bibinfo{person}{Xiangyu Ke},
  \bibinfo{person}{Yunjun Gao}, \bibinfo{person}{Xiaoliang Xu},
  \bibinfo{person}{Rentong Guo}, {and} \bibinfo{person}{Charles Xie}.}
  \bibinfo{year}{2024}\natexlab{a}.
\newblock \bibinfo{title}{Starling: An {I/O}-Efficient Disk-Resident Graph
  Index Framework for High-Dimensional Vector Similarity Search on Data
  Segment}.
\newblock
\newblock
\showeprint[arxiv]{2401.02116}
\urldef\tempurl \url{https://arxiv.org/abs/2401.02116}
\showURL{\tempurl}

\bibitem[\protect\citeauthoryear{{Weaviate}}{{Weaviate}}{2025}]{weaviate2025multivector}
\bibfield{author}{\bibinfo{person}{{Weaviate}}.}
  \bibinfo{year}{2025}\natexlab{}.
\newblock \bibinfo{title}{Multi-Vector Embeddings}.
\newblock
\newblock
\urldef\tempurl \url{https://docs.weaviate.io/weaviate/tutorials/multi-vector-embeddings}
\showURL{\tempurl}
\newblock
\shownote{Weaviate documentation; since version 1.29; accessed 2026-11-01.}

\bibitem[\protect\citeauthoryear{Weller, Boratko, Naim, and Lee}{Weller
  et~al\mbox{.}}{2026}]{weller2026limitations}
\bibfield{author}{\bibinfo{person}{Orion Weller}, \bibinfo{person}{Michael
  Boratko}, \bibinfo{person}{Iftekhar Naim}, {and} \bibinfo{person}{Jinhyuk
  Lee}.} \bibinfo{year}{2026}\natexlab{}.
\newblock \showarticletitle{On the Theoretical Limitations of Embedding-Based
  Retrieval}. In \bibinfo{booktitle}{\emph{Proceedings of the International
  Conference on Learning Representations (ICLR)}}.
  \bibinfo{publisher}{OpenReview.net}.
\newblock
\showeprint[arxiv]{2508.21038}
\urldef\tempurl \url{https://arxiv.org/abs/2508.21038}
\showURL{\tempurl}

\bibitem[\protect\citeauthoryear{Xu, Gao, Norris, Zhakubayev, Singh, Qi, Douze,
  and Long}{Xu et~al\mbox{.}}{2026}]{xu2026rabitqssd}
\bibfield{author}{\bibinfo{person}{Yuexuan Xu}, \bibinfo{person}{Jianyang Gao},
  \bibinfo{person}{Michael Norris}, \bibinfo{person}{Alibek Zhakubayev},
  \bibinfo{person}{Pankaj Singh}, \bibinfo{person}{Junjie Qi},
  \bibinfo{person}{Matthijs Douze}, {and} \bibinfo{person}{Cheng Long}.}
  \bibinfo{year}{2026}\natexlab{}.
\newblock \bibinfo{title}{{RaBitQ-SSD}: Split Codes and Pipelined {I/O} for
  {SSD}-Resident Vector Search}.
\newblock
\newblock
\showeprint[arxiv]{2610.02652}
\urldef\tempurl \url{https://arxiv.org/abs/2610.02652}
\showURL{\tempurl}

\bibitem[\protect\citeauthoryear{Xu, Liang, Li, Xu, Chen, Zhang, Li, Yang,
  Yang, Yang, et~al\mbox{.}}{Xu et~al\mbox{.}}{2023}]{xu2023spfresh}
\bibfield{author}{\bibinfo{person}{Yuming Xu}, \bibinfo{person}{Hengyu Liang},
  \bibinfo{person}{Jin Li}, \bibinfo{person}{Shuotao Xu}, \bibinfo{person}{Qi
  Chen}, \bibinfo{person}{Qianxi Zhang}, \bibinfo{person}{Cheng Li},
  \bibinfo{person}{Ziyue Yang}, \bibinfo{person}{Fan Yang},
  \bibinfo{person}{Yuqing Yang}, {et~al\mbox{.}}}
  \bibinfo{year}{2023}\natexlab{}.
\newblock \showarticletitle{{SPFresh}: Incremental In-Place Update for
  Billion-Scale Vector Search}. In \bibinfo{booktitle}{\emph{Proceedings of the
  29th Symposium on Operating Systems Principles}}.
  \bibinfo{publisher}{Association for Computing Machinery},
  \bibinfo{address}{New York, NY, USA}, \bibinfo{pages}{545--561}.
\newblock

\bibitem[\protect\citeauthoryear{Xue and Marcus}{Xue and Marcus}{2025}]{xue2025globalhash}
\bibfield{author}{\bibinfo{person}{Daniel Xue} {and} \bibinfo{person}{Ryan
  Marcus}.} \bibinfo{year}{2025}\natexlab{}.
\newblock \showarticletitle{Global Hash Tables Strike Back! An Analysis of
  Parallel {GROUP BY} Aggregation}.
\newblock \bibinfo{journal}{\emph{Proceedings of the VLDB Endowment}}
  \bibinfo{volume}{19}, \bibinfo{number}{3} (\bibinfo{year}{2025}),
  \bibinfo{pages}{523--535}.
\newblock
\urldef\tempurl \url{https://doi.org/10.14778/3778092.3778110}
\showDOI{\tempurl}

\bibitem[\protect\citeauthoryear{Yang, Qi, Zhang, Bengio, Cohen, Salakhutdinov,
  and Manning}{Yang et~al\mbox{.}}{2018}]{hotpot}
\bibfield{author}{\bibinfo{person}{Zhilin Yang}, \bibinfo{person}{Peng Qi},
  \bibinfo{person}{Saizheng Zhang}, \bibinfo{person}{Yoshua Bengio},
  \bibinfo{person}{William~W. Cohen}, \bibinfo{person}{Ruslan Salakhutdinov},
  {and} \bibinfo{person}{Christopher~D. Manning}.}
  \bibinfo{year}{2018}\natexlab{}.
\newblock \showarticletitle{{HotpotQA}: A Dataset for Diverse, Explainable
  Multi-hop Question Answering}. In \bibinfo{booktitle}{\emph{Proceedings of
  the 2018 Conference on Empirical Methods in Natural Language Processing}}.
  \bibinfo{publisher}{Association for Computational Linguistics},
  \bibinfo{address}{Brussels, Belgium}, \bibinfo{pages}{2369--2380}.
\newblock
\urldef\tempurl \url{https://doi.org/10.18653/v1/D18-1259}
\showDOI{\tempurl}

\end{thebibliography}

\endgroup
\clearpage
\end{document}